%% file: main.tex
\documentclass[sigconf]{acmart}
\usepackage{xspace}
\usepackage{algorithm}
\usepackage{algpseudocode}
\usepackage{amsmath}
\newcommand{\nebula}{\textsc{Nebula}\xspace}
\algrenewcommand{\algorithmiccomment}[1]{\hskip1em$\triangleright$ #1}
\newenvironment{tight_itemize}{\begin{itemize} \itemsep
-1.5pt}{\end{itemize}}

\usepackage{url}
\usepackage{hyperref}
\newcommand{\pheading}[1]{\vspace{4px}\noindent\textbf{#1}}
\newif\ifshowchanges
\showchangestrue

\newcommand{\rev}[1]{%
  \ifshowchanges
    \textcolor{blue}{#1}%
  \else
    #1%
  \fi
}

\showchangesfalse
\AtBeginDocument{%
  }

\copyrightyear{2027}
\acmYear{2027}
\setcopyright{cc}
\setcctype{by}
\acmConference[IUI '27]{32nd International Conference on Intelligent User Interfaces}{February 08--11, 2027}{Helsinki, Finland}
\acmBooktitle{32nd International Conference on Intelligent User Interfaces (IUI '27), February 08--11, 2027, Helsinki, Finland}
\acmDOI{10.1145/3817122.3872769}
\acmISBN{979-8-4007-2765-8/2027/02}

\begin{document}

\title[Document-Grounded Contextualization for Exploratory Data Analysis]
{Document-Grounded Contextualization\\
for Exploratory Data Analysis}

\author{Ian Thomas}
\affiliation{%
  \institution{University of North Carolina at Chapel Hill}
  \city{Chapel Hill}
  \state{North Carolina}
  \country{USA}}
  \affiliation{%
  \institution{Tableau Research}
  \city{Palo Alto}
  \state{California}
  \country{USA}}
\email{ithomas3@cs.unc.edu}

\author{Vidya Setlur}
\affiliation{%
  \institution{University of Michigan}
  \city{Ann Arbor}
  \state{Michigan}
  \country{USA}}
\affiliation{%
  \institution{Tableau Research}
  \city{Palo Alto}
  \state{California}
  \country{USA}}
\email{vsetlur@umich.edu}

\renewcommand{\shortauthors}{Thomas \& Setlur}

\begin{abstract}
\input{tex/00_abstract}

\end{abstract}



\begin{teaserfigure}
 \includegraphics[width=.98\textwidth]{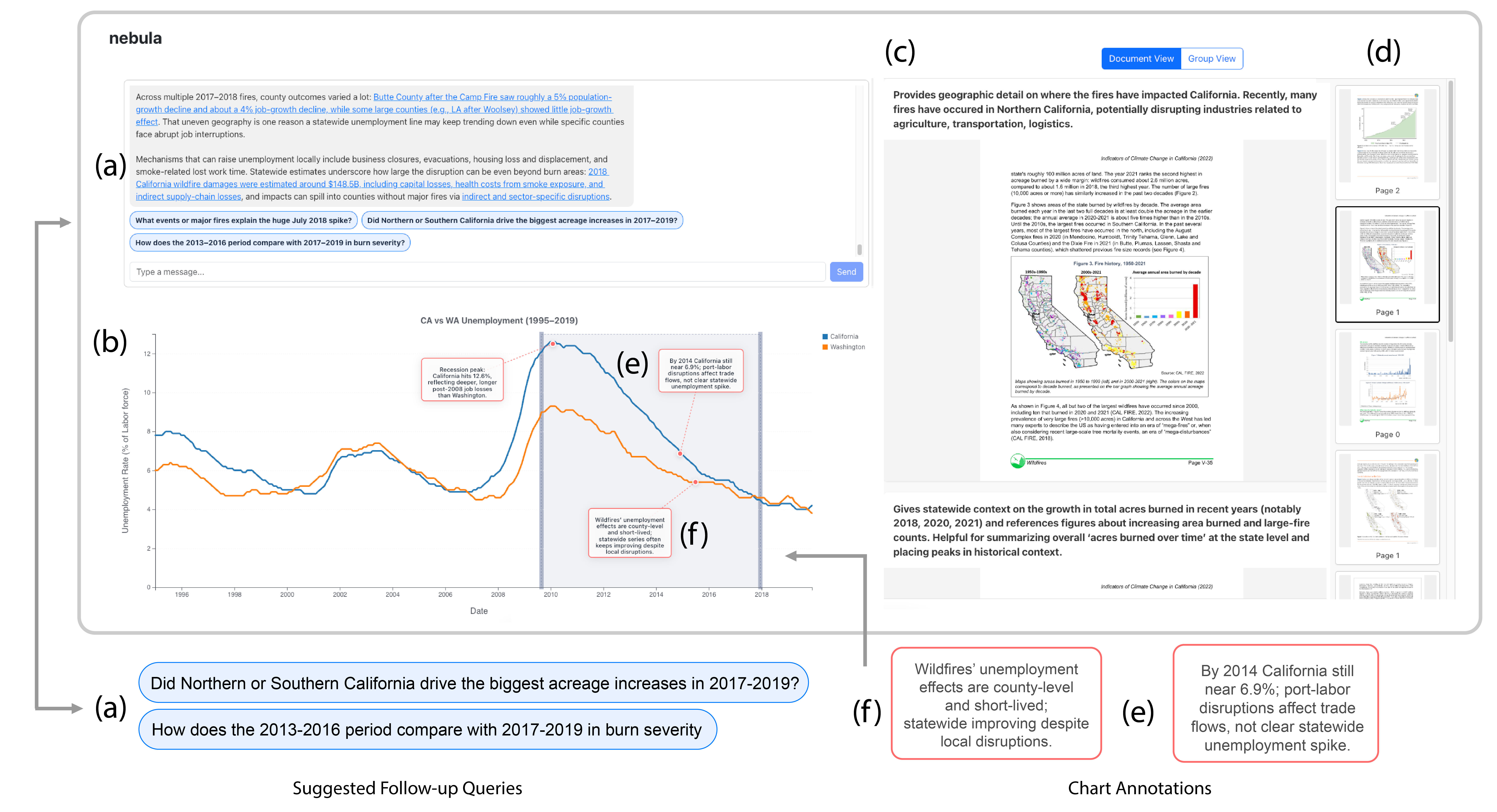}
  \caption{The \nebula~interface integrates conversational and visual interaction with document-grounded contextualization. (a) The \textit{chat window} supports natural language utterances, clickable citations, and system-suggested follow-up queries; (b) the \textit{visualization pane} supports direct interaction with the data and displays contextual annotations aligned with visual elements; (c) the \textit{document view} presents retrieved sources, with page thumbnails shown in (d). In this example, a user explores unemployment trends for California and Washington and selects the 2010--2018 interval, providing visual context that helps guide document retrieval and annotation generation.}
    \Description{Screenshot of the Nebula interface organized into three panes: a conversational chat window on the left, an interactive visualization in the center, and retrieved documents on the right. The visualization shows unemployment trends for California and Washington as a multi-line chart, with a selected interval spanning 2010 to 2018. Contextual annotations connect observed trends to information from retrieved documents. Enlarged callouts highlight examples of generated annotations and suggested follow-up questions. The document pane displays source summaries and page thumbnails for inspecting supporting evidence.}
  \label{fig:teaser}
\end{teaserfigure}


\maketitle

\section{Introduction}
\input{tex/01_introduction}

\section{Related Work}
\input{tex/02_related_work}

\section{Designing for Contextualized Visual Analysis}
\input{tex/03_design}

\section{Usage Scenario}
\label{sec:usage_scenario}
\input{tex/04_user_scenario}

\section{\nebula~System}
\input{tex/05_system}

\section{Preliminary Evaluation}

\input{tex/06_evaluation}

\section{Limitations and Future Implications}
\input{tex/07_limitations}

\section{Conclusion}
\input{tex/08-conclusion}

\section{Ethics Review for Human Participants}
This study was conducted in accordance with Salesforce's
internal research policies. All participants provided
informed consent, and data handling practices adhered to
the company's ethics, privacy, and confidentiality standards.
\bibliographystyle{ACM-Reference-Format}
\bibliography{main}

\end{document}

%% file: tex/00_abstract.tex
While visual analytics tools play an important role in exploratory data analysis (EDA), they often capture what is happening in the data but lack the surrounding context needed to support deeper interpretation. This context is often found in documents, web articles, and reports, which remain largely decoupled from visual analytics workflows. We investigate how an intelligent visual analytics interface can bring document-based context into the flow of exploratory analysis. To this end, we present \nebula, a mixed-initiative research prototype that combines conversational input, direct visualization interaction, and document retrieval to contextualize visual patterns. Rather than relying on natural language alone, \nebula~employs user utterances together with visualization state and interaction context, such as selected marks, brushed regions, and temporal ranges, to retrieve relevant information from a pre-indexed document corpus and generate document-grounded annotations aligned with specific values, regions, and patterns. The system adapts the semantic granularity of these annotations to the user's analytical focus, ranging from descriptions of visual structure and data values to pattern- and context-level interpretations. In a \rev{preliminary evaluation} with 12 data practitioners, participants valued connecting visual patterns with supporting documents and used the resulting context to interpret observations, formulate possible explanations, and develop follow-up hypotheses. These findings highlight opportunities and design considerations for integrating structured data with document-based context in visual analytics, including grounding, provenance, information prioritization, and user control.

%% file: tex/01_introduction.tex
Visual analytics tools have become foundational for exploratory data analysis (EDA)~\cite{tableau,powerbi,watsonanalytics}, enabling users to derive insights through direct manipulation and visual exploration. Yet the evidence available within a visualization is often bounded by the focal dataset. Information needed to interpret observed patterns may instead reside in reports, policy documents, news articles, and other sources. We refer to such information as \textit{external context}: information not contained in the focal dataset but made available to the analytical system through a separate document corpus. Because these sources remain largely decoupled from visual analytics workflows, analysts must often move between visualizations and documents to determine which contextual evidence is relevant.

Natural language interfaces (NLIs) have enabled more flexible, conversational interactions with data~\cite{dataTone,eviza,analyza,tableauAgent2025,googleLookerConversationalAnalytics2024,microsoftPowerBIQA2025,maddigan2023chat2vis,dibia2023lida}, while large language models (LLMs) and retrieval-augmented generation (RAG) increasingly support synthesis across structured and unstructured information~\cite{brown:2020,openai2025gpt52,Bai2022ConstitutionalAH}. However, textual queries alone may leave the object or scope of an analytical question underspecified. A question such as ``\textit{What distinguishes these cases?}'' may refer to a brushed interval, selected marks, or a non-contiguous cluster. Visualization state can therefore complement language by grounding \textit{what} the analyst is referring to and \textit{where} retrieved context should be associated with the visual evidence.

To investigate this opportunity, we introduce \nebula, a mixed-initiative visual analytics system for document-grounded contextualization during EDA. Given a focal dataset and a pre-indexed corpus of contextual documents, \nebula~combines natural language with visualization state and direct interaction to establish analytical focus, retrieve relevant document evidence, and align contextual annotations with corresponding visual elements. Interaction complements rather than replaces language: selecting a mark, brushing a range, or lassoing a cluster provides a direct specification of the visual referent without requiring the analyst to reconstruct it in text. \nebula~also adapts annotation scope to the analyst's focus, from individual observations to broader patterns and trends. Figure~\ref{fig:teaser} illustrates this workflow. Our contributions are:

\begin{tight_itemize}
\item A visualization-aware contextualization approach that combines natural language, visualization state, and interaction as complementary signals for aligning document retrieval with specific values, regions, and patterns.

\item A mixed-initiative visual analytics prototype that integrates document retrieval with adaptive, document-grounded annotations whose scope and placement reflect the analyst's current visual focus.

\item A preliminary user evaluation with 12 data practitioners providing evidence of how participants used document-grounded context to interpret observations and develop follow-up hypotheses, while surfacing design considerations around grounding, provenance, information prioritization, and user control.

\end{tight_itemize}

%% file: tex/02_related_work.tex
Our research draws on three areas: (1) visual analytics and contextual reasoning, (2) NLIs and mixed-initiative interfaces for visualization, and (3) retrieval-augmented systems and AI-driven analysis.

\subsection{Visual Analytics and Contextual Reasoning}

Visual analytics supports iterative exploration, hypothesis generation, and interpretation through interaction~\cite{pirolli2005sensemaking,Keim2008}. Yet contextual information needed to explain observed patterns often resides outside the focal dataset, requiring analysts to reconcile visual evidence with separate sources.

Prior work provides interpretive support through automatically surfaced patterns and outliers~\cite{voyager,Cui2018DataSitePV,Demiralp2017ForesightRD}, narrative and annotation techniques~\cite{segel:2010,hullman:2013}, and tighter connections between text and visualization~\cite{thomas_assessing_trust}. This includes contextual annotations derived from textual sources~\cite{contextifier,almanac}, visualizations generated from unstructured news content~\cite{newsviews}, explicit links between text and charts~\cite{latif-kori:2022}, and movement between claims, data, and visual evidence~\cite{datadive}. Coordinated views similarly connect heterogeneous representations~\cite{roberts:2007}.
Most relevant to our work, prior research has inferred analytical focus from visualization interactions to surface related external articles~\cite{zhou:2021}. We build on this direction by combining visualization state with conversational input to retrieve document evidence and associate it with specific values, regions, and patterns. \rev{Our goal is therefore not simply to link text and visualization, but to align retrieved context with an analyst's evolving focus during EDA. Here, we use \textit{evolving analytical focus} to refer to the changing object and scope of analysis as analysts move through successive utterances, visualization states, and direct interactions such as selections or brushed regions.}

\subsection{NLIs and Mixed-Initiative Interfaces for Visualization}

NLIs support conversational interaction with data through intent parsing, visualization generation, ambiguity resolution, and follow-up dialogue~\cite{dataTone,eviza,talk2Data}. These systems address different stages of the analytic exchange. Analyza supports conversational queries over structured data~\cite{analyza}, whereas DataTone exposes ambiguous interpretations during visualization construction and lets users correct them through widgets~\cite{dataTone}. Eviza supports dialogue within an existing visualization~\cite{eviza}, and Talk2Data decomposes complex analytical questions into simpler queries answered with annotated views~\cite{talk2Data}. Together, they show how language can specify questions, guide visual responses, and sustain exploration of the focal dataset.

A second line of work addresses what an underspecified request means in the current analytic context. Hearst et al. examine defaults for vague modifiers~\cite{hearst2019toward}, Setlur et al. infer missing analytical specifications~\cite{setlur2019inferencing}, and Hoque et al. use conversational pragmatics to interpret follow-up queries~\cite{hoque2017applying}. Orko combines language with direct manipulation in network exploration~\cite{srinivasan2018orko}; MIVA extends multimodal interaction to coordinated dashboard views~\cite{chowdhury2021miva}. These studies make the visual referent an integral part of interpreting a request, motivating our use of selected marks and regions when constructing document searches.

More recent LLM-based systems enable increasingly expressive interaction across spreadsheets, notebooks, and visual analytics environments~\cite{microsoftCopilotExcel,Wang2025JupybaraOA,TableauAgent,Hong2023ConversationalAT,Xie2024WaitGPTMA}.
These newer systems differ in the assistance they provide: Jupybara supports analysis and data storytelling in notebooks~\cite{Wang2025JupybaraOA}, AI Threads helps analysts manage conversational context while creating and refining views~\cite{Hong2023ConversationalAT}, and WaitGPT makes agent-generated analysis steps visible and steerable~\cite{Xie2024WaitGPTMA}. IConVA likewise combines conversation and visualization interaction; it tracks selections, zoom, and click history and includes a RAG component alongside its visualization generator~\cite{jurado2026iconva}. These systems underscore the need to specify how an interface uses visual state, what retrieval contributes, and how users inspect its output. \rev{A complementary perspective concerns how contextual recommendations are surfaced within visual analytics interfaces. Zhou et al.~\cite{zhou2023designspace} characterize a design space for presenting content recommendations along dimensions including directness, forcefulness, stability, and granularity. In \nebula, retrieved sources remain available in the document view while document-grounded annotations appear next to relevant visual elements, combining an inspectable source list with contextual guidance embedded in the visualization.}

Natural language provides a flexible means of expressing analytical intent, but follow-up questions may implicitly refer to visualization state, such as selected records, brushed intervals, or visible patterns. We therefore treat language and visualization state as complementary: language expresses what the analyst wants to know, while interaction can establish which visual evidence the question concerns. \nebula~uses this combined context to guide document retrieval and annotation.

\subsection{Retrieval-Augmented Systems \& AI-Driven Analysis}

Retrieval-augmented generation (RAG) grounds language-model outputs in retrieved knowledge~\cite{lewis2020retrieval,procko:2024,ARSLAN20243781,fan:survey:2024,gao2024retrievalaugmentedgenerationlargelanguage}. Systems including Chat2Data~\cite{Chat2Data}, Blended RAG~\cite{BlendedRAG2024}, and MetaGen RAG~\cite{MetaGenRAG} combine semantic retrieval, metadata filtering, and LLM-based synthesis across structured and unstructured information. Vision-language approaches further extend retrieval to visually rich documents such as reports containing charts, tables, and infographics~\cite{hu2024mplug,yu2025visrag}. ColPali~\cite{faysse2025colpali} and VisRAG~\cite{yu2025visrag}, for example, preserve visual and spatial information during retrieval. \nebula~uses these capabilities as components of an interactive system rather than proposing a new general-purpose retrieval model.

LLMs have also enabled proactive and agent-assisted analytical systems that recommend steps, automate operations, and support exploration across data and documents~\cite{proactiveVA_vis26,lightVA_vis25,HINTs_vis26,biswas2025vizgenie}. In many such systems, retrieval is scoped primarily through textual or agent-generated requests. Visual analysis provides additional state, including selected records, temporal intervals, and spatial regions that can indicate the evidence currently under examination.

Across these areas, our work addresses a specific intelligent-interface problem: aligning document-based evidence with an analyst's evolving focus during visual exploration. \nebula~combines natural language and visualization state to specify that focus, retrieve relevant evidence, and associate contextual annotations with the visual elements under examination.

%% file: tex/03_design.tex
To ground \nebula~in analysts' existing practices, we examined how data practitioners seek and incorporate contextual information beyond the focal dataset during exploratory analysis.

\subsection{Formative Study}

We conducted semi-structured interviews with 16 data practitioners ($P1$--$P16$) recruited at an analytics customer conference. Participants included analysts, data scientists, analytics managers, and technical leads across domains including marketing, finance, consulting, healthcare, aviation, gaming, and sports analytics. All had experience with visual analytics environments such as Tableau, Power BI, or Python-based tools.

Interviews lasted approximately 30 minutes and focused on (1) current practices for interpreting data patterns using contextual information and (2) opportunities for integrating such information into visual analytics workflows. Participants discussed the sources they rely on, how they connect context to observations, and challenges in identifying, validating, preserving, and communicating explanations. Sessions were documented through detailed notes and analyzed using inductive qualitative coding followed by affinity analysis. Recurring practices, challenges, and desired capabilities were grouped into higher-level themes that informed the design goals below.

\subsection{Findings}

Our analysis identified six recurring needs surrounding contextual information during EDA.

\pheading{Context is fragmented across analytical workflows.}
Participants relied on reports, slide decks, spreadsheets, web resources, and organizational knowledge, but these sources typically existed outside the visualization environment. As $P4$ noted, ``\textit{I often have to leave the dashboard, search for context elsewhere, and then come back to make sense of what I'm seeing.}'' This separation required analysts to manually connect contextual evidence with their observations.

\pheading{Contextual knowledge is difficult to capture and preserve.}
Relevant information often existed as tacit knowledge, historical memory, or disconnected artifacts. $P7$ explained, ``\textit{We might remember that a campaign drove this spike, but that context usually lives in someone’s memory or an old slide deck}.'' Such practices make contextual interpretations difficult to share, revisit, and maintain over time.

\pheading{Context needs to be associated with specific visual evidence.}
Participants frequently sought explanations for localized patterns such as spikes, dips, and outliers. $P11$ observed, ``\textit{When I see a cluster of outliers, I know something happened, but there’s nothing in the chart that tells me what those points actually correspond to}.'' This motivates explicitly linking contextual evidence to the visual elements under examination. However, contextual coincidence should not be presented as causal evidence; systems must preserve provenance and support analyst judgment.

\pheading{Finding and synthesizing context introduces substantial overhead.}
Analysts described searching across sources, assessing relevance, reconciling evidence, and summarizing findings as a substantial part of analysis. As $P1$ explained, ``\textit{I have to dig through reports, emails, and dashboards to piece together what happened, and then summarize it myself}.'' Thus, the challenge extends beyond retrieval to organizing context in a form that can be interpreted alongside the data.

\pheading{Annotations are useful but difficult to maintain.}
Participants valued annotations for explaining and preserving contextual knowledge but described current practices as manual and brittle. $P8$ noted that relevant context often ``\textit{ends up in a separate doc or gets lost over time}.'' This suggests a role for annotations as persistent links between contextual evidence and the data to which it pertains.

\pheading{Visualization interaction can communicate analytical focus.}
Participants wanted interactions already used during exploration to help specify what should be contextualized. As $P3$ said, ``\textit{If I highlight a spike or select a time range, I want the system to tell me what was happening right there}.'' Selection and brushing can complement language by grounding the object and scope of a follow-up question without requiring analysts to restate the corresponding visual state. Participants also emphasized control over surfaced context and access to its sources.

\subsection{Design Goals}

These findings informed six design goals for \nebula:

\pheading{DG1. Bring contextual evidence into the flow of analysis.}
Provide relevant context alongside visual exploration, reducing the need to move between visualizations and separate information sources~\cite{pirolli2005sensemaking}.

\pheading{DG2. Ground context in visual referents.}
Associate contextual evidence with the values, marks, intervals, regions, or patterns to which it pertains~\cite{strikingBalance,kim:2021}.

\pheading{DG3. Use language and visualization interaction as complementary signals.}
Use language to express the analytical question and visualization state to establish its object and scope, jointly guiding contextual retrieval~\cite{schneiderman:1983,horwitz:1999,heer:2012}.

\pheading{DG4. Preserve grounding and provenance.}
Maintain links among contextual information, source documents, and corresponding data elements so analysts can inspect and revisit supporting evidence~\cite{marshall:1998,psallidas:2018}.

\pheading{DG5. Support synthesis without overwhelming the visualization.}
Organize, summarize, and prioritize contextual information according to the analyst's current focus~\cite{segel:2010,datatales}.

\pheading{DG6. Balance automation with transparency and user control.}
Support analyst judgment by exposing provenance, enabling evidence inspection, and avoiding presentation of retrieved associations as established causal explanations~\cite{amershi:2019,saleh:2024}.

%% file: tex/04_user_scenario.tex
To illustrate how \nebula~aligns document-based context with an analyst's evolving focus, we present a scenario involving wildfire analysis.

\begin{figure*}[ht]
\centering
\includegraphics[width=\textwidth]{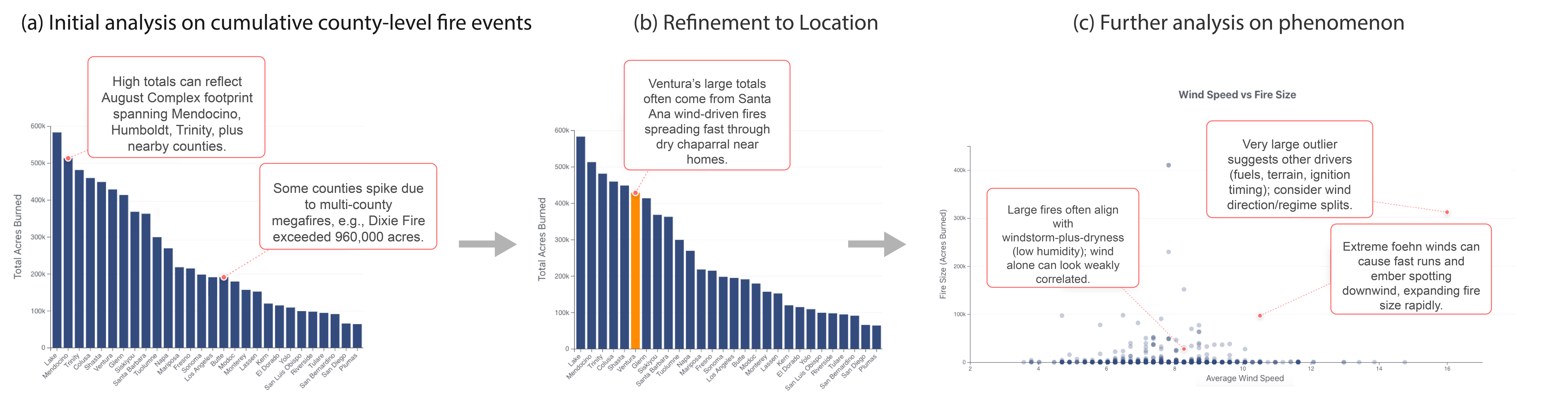}
\caption{Usage scenario for \nebula. An analyst explores wildfire activity at the county level by (a) examining cumulative fire events, (b) focusing on a specific county, and (c) investigating a related phenomenon using document-grounded context. Annotations are enlarged for readability.}
\Description{Three panels illustrate successive stages of an analyst's wildfire exploration. Panel (a) shows a bar chart of cumulative wildfire counts across California counties, with contextual annotations associated with individual bars. Panel (b) shows the analyst focusing on Ventura County and retrieving document-based evidence about potential contributing factors. Panel (c) shows a scatter plot relating wind speed to fire size, supporting further investigation of wildfire patterns. Enlarged annotation callouts illustrate how retrieved document context changes with the analyst's visual selections and follow-up questions.}
\label{fig:scenario}
\end{figure*}

Sol is an analyst informing a policy decision about water allocation. She begins with a structured dataset of California wildfire events and a pre-indexed collection of relevant reports from her organization's knowledge base. Because the dataset records where and when fires occurred but not the broader conditions surrounding them, Sol uses \nebula~to connect observed patterns with document-based context.

She first asks, ``\textit{Which county has the most fires?}'' \nebula~generates a bar chart of cumulative wildfire counts and retrieves documents relevant to the counties represented in the visualization, surfacing contextual information alongside the corresponding visual elements (Figure~\ref{fig:scenario}a).

Sol then selects Ventura County (Figure~\ref{fig:scenario}b) and asks, ``\textit{What would cause fires in this county?}'' The selection grounds the referent, ``this county,'' while the utterance specifies the information sought. \nebula~combines these signals to prioritize evidence associated with Ventura County and surface potential contributing factors described in the retrieved sources.

Among the retrieved context, Sol encounters references to downwind conditions and asks, ``\textit{What is downwind and how is it related to fires?}'' \nebula~generates a scatter plot relating wind speed to fire size and retrieves relevant scientific reports (Figure~\ref{fig:scenario}c). The retrieved evidence is presented as contextual information rather than as proof of a causal relationship.

Sol notices several points that deviate from the broader distribution and lassos them. This interaction precisely specifies a non-contiguous subset that would be cumbersome to enumerate in language. \nebula~uses the selected cases together with the conversational and visualization context to retrieve more targeted evidence, which Sol can inspect when formulating and evaluating hypotheses about the observed differences.

Across the scenario, \nebula~uses language and visualization state as complementary signals: language expresses the analytical question, while interaction identifies the visual evidence to which it refers. Retrieved document context is then aligned with that focus to support, rather than replace, the analyst's interpretation.

%% file: tex/05_system.tex
\begin{figure*}[ht] 
    \centering
    \includegraphics[width=\textwidth]{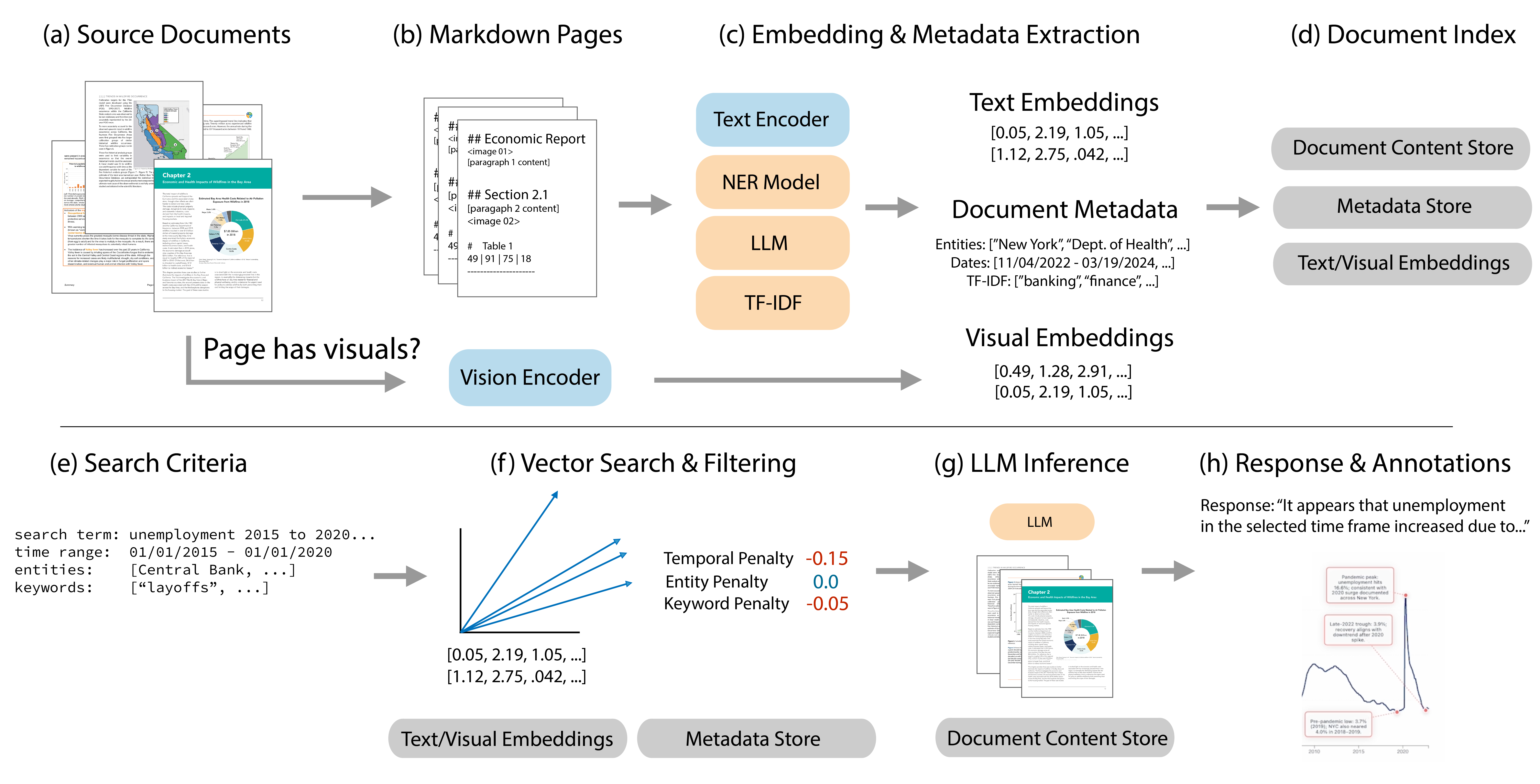}
 \caption{Overall system pipeline for document indexing (top row, a--d) and retrieval and inference (bottom row, e--h) in \nebula. Source documents (a) are converted to Markdown using Marker (b) to extract text, tables, and embedded content (e.g., images and charts). Extracted text is embedded using a text encoder (c), and pages containing visual content are additionally embedded using a vision-language model. Metadata is extracted from the text, and the embeddings, metadata, and original document content are stored in an index (d). During retrieval, a structured search criteria object is constructed (e), and vector search and metadata-aware reranking are performed over the indexed representations (f). An LLM synthesizes the selected evidence (g) to generate a response and contextual annotations (h). Embedding models are shown in light blue, other computational components (transformer-based NER, LLMs, and TF-IDF vectorization) in orange, and index storage components in grey. The index is populated during preprocessing (d) and accessed during retrieval and inference (f--h).}
 \Description{A two-row diagram illustrating Nebula's document indexing and retrieval pipeline. The top row shows offline preprocessing, in which source documents are converted to Markdown, encoded using textual and visual embedding models, enriched with metadata, and stored in an index. The bottom row shows runtime processing, in which structured search criteria guide vector search and metadata-aware reranking. Retrieved evidence is passed to a language model to generate conversational responses and contextual visualization annotations. The shared document index connects the preprocessing and runtime stages. Colors distinguish embedding models, computational components, and index storage.}
\label{fig:pipeline}
\end{figure*}

Building on insights from our formative study, we implemented \nebula~as a mixed-initiative visual analytics system for aligning document-based context with an analyst's evolving focus during exploratory analysis. The current prototype operates over structured tabular datasets and an indexed corpus of contextual documents, including PDFs, webpages, and PowerPoint files. Rather than treating document retrieval as a standalone capability, \nebula~integrates four components into a common analytical workflow: document indexing, visualization generation, context retrieval, and document-grounded annotation generation. Users express analytical intent through natural language utterances and direct visualization interactions, such as selecting marks or brushing regions, while visualization state and document metadata provide additional signals for scoping retrieval. Retrieved evidence is then used to generate contextual responses and annotations that are grounded in source documents and associated with specific values, regions, or patterns in the visualization.

\subsection{System Overview}
We organize \nebula~into four functional modules: (1) \textit{document indexing} (\S\ref{sec:indexing}), (2) \textit{user interface and visualization generation} (\S\ref{sec:interface}), (3) \textit{retrieval} (\S\ref{sec:retrieval}), and (4) \textit{annotation generation} (\S\ref{sec:annotation_generation}). During preprocessing, the document indexing module transforms the user-provided document corpus into textual, visual, and metadata representations that can subsequently be searched. At runtime, the interface captures the user's natural language utterance together with the current visualization state and any direct interactions, while the visualization-generation component translates analytical requests into appropriate data transformations and visual encodings. The retrieval module combines these signals to construct and rank searches over the indexed document corpus. Finally, the annotation-generation module synthesizes retrieved evidence with relevant data and visualization state to produce document-grounded responses and annotations associated with the visual elements under examination. These modules form a pipeline in which analytical intent is progressively translated from conversational and visual input into retrieval constraints and, ultimately, contextual information presented within the visualization. \rev{Figure~\ref{fig:pipeline} illustrates this overall architecture, distinguishing offline document indexing from interaction-conditioned retrieval and annotation generation at runtime.}

\nebula~is implemented as a React web application with D3.js for visualization rendering and interaction. A Python/Flask backend implements document indexing and retrieval, data and statistical computations, visualization-generation logic, and integration with OpenAI GPT-5.2~\cite{openai2025gpt52} for language-based components. The following sections describe the representation, parameters, and decision logic used within each module. LLM prompts used by the system are provided in the supplementary material.

\subsection{Document Indexing}
\label{sec:indexing}
To ground contextual information in visual elements (\textbf{DG2}) and preserve reusable, document-grounded context (\textbf{DG4}), \nebula~constructs a multimodal index over the document corpus. The indexing pipeline is guided by three requirements arising from the interaction model: (1) support retrieval from visually rich documents whose meaning may not be captured by text extraction alone; (2) represent entities and temporal information that can be matched to visualization state, such as selected counties or brushed time intervals; and (3) preserve exact lexical signals that complement semantic similarity. We therefore combine visual and textual embeddings with structured metadata and sparse lexical representations. This indexing pipeline is an enabling component of \nebula's interaction-grounded contextualization rather than a new general-purpose retrieval model; individual indexing models are modular and can be replaced as retrieval methods evolve.

\begin{figure*}[ht] 
    \centering
    \includegraphics[width=\textwidth]{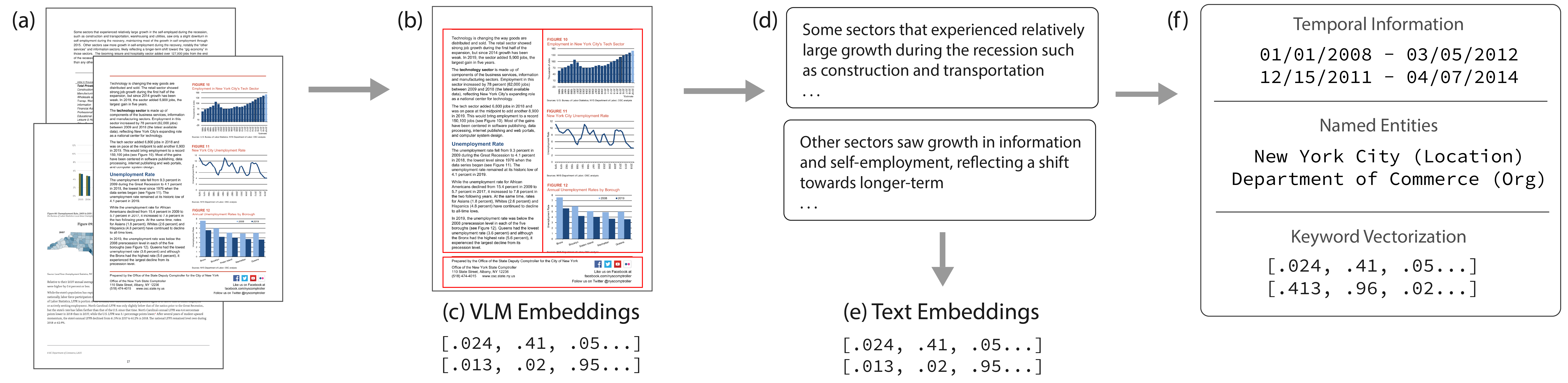}
 \caption{Document indexing pipeline in \nebula. (a) Source documents are provided as PDFs, PowerPoint files, or webpages and (b) converted to Markdown for content extraction. The pipeline then constructs complementary visual and textual representations: (c) pages containing visual content (e.g., charts, figures, or embedded images) are additionally encoded using page-level vision-language model (VLM) embeddings, while (d) extracted text is partitioned according to heading or page boundaries. (e) Each text partition is embedded for semantic retrieval and (f) enriched with metadata, including temporal ranges and named entities, as well as TF-IDF representations used during retrieval.}
 \Description{A six-part diagram showing Nebula's document indexing pipeline. Source documents, including PDFs, PowerPoint files, and webpages, are first ingested and converted to Markdown to extract their content. For pages containing visual material such as charts, figures, or embedded images, the system computes page-level vision-language embeddings. In parallel, extracted text is divided into partitions based on heading structure or page boundaries. Each text partition is then embedded for semantic retrieval. Finally, the text partitions are enriched with metadata, including temporal ranges and named entities, along with TF-IDF representations used later during retrieval.}
    \label{fig:indexing}
\end{figure*}

Documents are processed through the indexing pipeline shown in Figure~\ref{fig:indexing}. Source files, including PDFs, PowerPoint files, and webpages, are converted to structured Markdown that preserves headings, formatting, and tables~\cite{paruchuri2024marker}. From this representation, \nebula~constructs complementary visual and textual indices. Pages containing visual content, such as charts, figures, or embedded images, are additionally represented using page-level vision-language model (VLM) embeddings (Figure~\ref{fig:indexing}c). We use ColPali~\cite{faysse2025colpali}, which is designed for retrieval over visually rich document pages and allows visual structure to participate in retrieval without first reducing the page entirely to extracted text. The textual content is partitioned at heading or page boundaries (Figure~\ref{fig:indexing}d), producing retrieval units that retain local semantic coherence while remaining sufficiently fine-grained to associate evidence with particular visual elements (\textbf{DG2--DG4}). Each retrieval candidate is therefore identified by its source document and page or section rather than representing an entire document.

For each text partition, we construct three complementary representations: a dense semantic embedding, structured metadata, and a sparse lexical representation. These representations serve different purposes rather than competing as alternative retrieval mechanisms. Dense embeddings provide semantic similarity; metadata captures constraints that can be derived from analytical context; and sparse features preserve exact terminology that may be diluted in dense representations.

For metadata, we extract named entities and temporal ranges because these attributes map directly to common visualization and interaction signals in \nebula. For example, selecting a county provides a geographic entity constraint, while brushing a portion of a time-series chart specifies a temporal interval that can be matched against document metadata. We therefore use a hybrid extraction strategy that separates high-throughput identification from ambiguity-sensitive normalization. Named Entity Recognition (NER) is performed using a RoBERTa-based transformer~\cite{spacy}, which supports efficient, reproducible batch processing over the document corpus. Temporal expressions, by contrast, can be implicit, relative, or expressed in heterogeneous forms (e.g., ``last summer'', ``Q2 2021'', or ``between 2018 and 2020''), so we employ an LLM to normalize them into a consistent ISO date-time representation. This division allows \nebula~to use a lightweight local model for routine entity extraction while applying more flexible language reasoning only where it is most useful. Prior work reports strong performance for transformer-based models on complex NER tasks~\cite{mehta-varma-2023-llm}; however, the specific extraction models are modular, and other LLM-based alternatives could be substituted without changing the downstream interaction or retrieval architecture.

Each text partition is also encoded as a dense vector using \texttt{all-MiniLM-L6-v2}~\cite{reimers2019sentence}. We selected a compact sentence-embedding model for the prototype to provide efficient and reproducible semantic encoding during both indexing and interactive retrieval. We do not claim that this model provides state-of-the-art retrieval accuracy relative to more recent embedding families; rather, the architecture treats the embedding function as a replaceable component. More recent embedding models can therefore be substituted without changing how visualization state, metadata, and conversational context are incorporated downstream. This distinction is important because the contribution of \nebula~lies in how multiple signals of analytical focus are used to contextualize retrieval, rather than in a new embedding model.

Dense similarity alone, however, can underweight exact lexical cues that are important for analytical contextualization, including named places, industries, event names, or specialized terminology. We therefore use TF-IDF as a complementary sparse signal rather than as the primary retrieval representation. This design follows prior work showing benefits from combining dense semantic and sparse lexical evidence during retrieval and reranking~\cite{luan2021sparse,santhanam-etal-2022-colbertv2}. For example, a semantically relevant document may discuss employment broadly, while an analyst's question about a particular industry may depend on exact references to terms such as ``agriculture'', ``manufacturing'', or ``technology.'' The sparse representation helps preserve these distinctions during reranking.

TF-IDF vectors are computed over the indexed corpus after English stop-word removal, with $\mathrm{min_df}=2$ and $\mathrm{max_df}=0.95$. To improve lexical recall across related terminology, we augment the corpus vocabulary with up to three nearest neighboring terms in embedding space and up to two single-token WordNet synonyms when those terms occur in the fitted vocabulary. These limits were chosen conservatively to bound expansion rather than tuned against the evaluation tasks, and we did not perform a sensitivity analysis over these parameters. We therefore treat them as prototype configuration choices rather than optimized values. The resulting sparse representations contribute to the ranking function described in \S\ref{sec:retrieval}, where their effect is combined with semantic similarity and metadata alignment.

Following partitioning and metadata extraction, \nebula~stores each retrieval unit together with its source provenance, extracted metadata, and sparse representation. Dense text embeddings are indexed using FAISS~\cite{johnson2019faiss}, while visual page embeddings provide a complementary retrieval path for visually rich content. At runtime, these indexed representations do not independently determine relevance. Instead, the retrieval module combines them with signals derived from the user's utterance and current visualization state, as described in \S\ref{sec:retrieval}. This separation between indexing and interaction-conditioned ranking allows the underlying representation models to evolve independently of \nebula's interaction design.

\pheading{Indexing cost and reuse.} \rev{Indexing is performed as an offline preprocessing step rather than during each analytical interaction. On a dedicated cloud compute instance (Heroku's Performance-XL x86\_64 Linux dyno, with 8 dedicated vCPUs and 62 GB of RAM), indexing the 83-document evaluation corpus ($>$2200 pages) required approximately 2~h~11~min, or 3.53~s per page and 97.2~s per document (which varied by page count, ranging from 4 to 147 pages in our document set) on average. Once constructed, the resulting textual, visual, and metadata indices can be reused across multiple analyses that draw on the same document collection; re-indexing is required only when the corpus is changed. This amortizes the setup cost in settings such as organizational knowledge bases or recurring analyses over a shared domain corpus. We have not evaluated indexing performance at substantially larger corpus scales, so characterizing scalability beyond the current collection remains future work.}

\subsection{User Interface and Visualization Generation}
\label{sec:interface}
The \nebula~interface (Figure~\ref{fig:teaser}) comprises three components: a \textit{chat interface} for natural language input, a \textit{visualization pane} for exploring the focal dataset, and a \textit{document view} for inspecting retrieved contextual evidence (\textbf{DG1}). A user utterance initiates two parallel processes: visualization generation over the structured dataset and contextual retrieval over the indexed document corpus. Retrieved documents populate the document view and ground both the summarized response shown in the chat interface (Figure~\ref{fig:teaser}a) and contextual annotations associated with the visualization. Citations in generated responses identify the supporting document and page; selecting a citation scrolls the document view to the corresponding source. Retrieved documents are also grouped by recurring topics, such as geographic, economic, or industry-related context, to facilitate inspection of supporting evidence. 

\rev{Conversational responses therefore provide page-level provenance, whereas synthesized visualization annotations may combine evidence from multiple retrieved sources and do not currently expose a claim-level mapping between each generated statement and its supporting passage.}

\pheading{Visualization generation.} To generate a visualization response, \nebula~first constructs a compact profile of the focal dataset containing column names and inferred types, missingness, cardinality, numeric or temporal ranges, representative values, and summary statistics. Representative samples include the first three rows, last three rows, and three randomly selected rows, together with up to five common values for categorical fields. This profile provides the LLM with sufficient information to reason about plausible field mappings without including the entire dataset in the prompt.

The visualization-generation component receives the user's utterance and dataset profile and produces a constrained visualization specification. For follow-up requests, it additionally receives the current chart specification and relevant interaction state, allowing references such as ``\textit{these counties}'' or ``\textit{this time period}'' to be resolved against the current visualization. Document metadata does not determine the visual encoding; it is used downstream for contextual retrieval. This separation keeps visualization generation grounded in the structured dataset while allowing document evidence to contextualize the resulting view.

Building on principles from systems such as \textit{Show Me}~\cite{showme}, which map data characteristics to appropriate visual encodings, \nebula~uses an LLM to operationalize this mapping in response to the user's analytical request. The model selects among the visualization types supported by the current prototype, i.e., bar, line, and scatter plots, and assigns dataset fields to the corresponding encodings. For example, ``\textit{Which county had the highest fire count?}'' maps a categorical county field and aggregated fire count to a bar chart, whereas ``\textit{Show wind speed and fire size}'' maps two quantitative fields to a scatter plot.

Rather than allowing the LLM to generate arbitrary visualization code, \nebula~constrains its output to a predefined specification containing chart type, $x$ and $y$ fields, labels, title, an optional scatter-size field, and supported filter and group-and-aggregate operations. This constrained representation was chosen to make generated views predictable, executable, and compatible with the interaction and annotation mechanisms used downstream. The current prototype does not expose color encodings, arbitrary sorting, faceting, or coordinated multi-view compositions. 

When an utterance implies filtering, grouping, or aggregation, these operations are represented explicitly and executed over the dataset before rendering. Let $C$ denote the set of columns in the focal dataset. Row-level filters are represented as $(c,\omega,v)$, where $c \in C$ is a column, $\omega \in \{=,\neq,>,\geq,<,\leq,\in\}$ is an operator, and $v$ is a value. Grouped aggregations are represented as $(g,c,f_{\text{stat}})$, where $g \in C$ is the grouping dimension, $c \in C$ is the measure, and $f_{\text{stat}} \in \{\text{mean, sum, count, min, max, median}\}$ is the aggregation function. For example, ``\textit{show the average wildfire damage over time}'' results in temporal grouping followed by a mean aggregation before visualization.

\nebula~also computes chart-specific statistics over the rendered data to characterize potentially salient visual structure (\textbf{DG2}). For line charts, these include extrema and trend information; for scatter plots, they include regression trends and candidate outliers~\cite{voyager}. These statistics do not determine whether a retrieved explanation is correct or causal. Instead, they provide structured descriptions of the visual evidence that can be used by the retrieval and annotation modules to align contextual information with features currently represented in the chart.

\pheading{Extensibility to additional chart types.} \rev{Extending \nebula~beyond bar, line, and scatter plots primarily requires defining the encodings, supported interactions, salient visual features, and chart-specific statistics for each new representation. These additions determine how visualization state and user interactions are serialized into the shared analytical-context representation used downstream. The retrieval architecture itself remains largely unchanged because it operates over semantic, lexical, entity, and temporal criteria derived from that representation rather than directly on a particular chart type.}

\pheading{Interaction state and analytical focus.}
Users can further specify analytical focus through mark selection and document drag-and-drop. Clicking, brushing, or lassoing marks identifies particular records or regions of the visualization (\textbf{DG3}). Each selection is serialized as a structured interaction state containing the selected tuples or spatial extent, encoded fields, mark type, and summary statistics over the selected subset. Consequently, a follow-up utterance such as ``\textit{What happened <here>?}'' can be interpreted together with the selected visual referent rather than requiring the user to enumerate the corresponding records in language.

For each selection $S_{\text{selected}}$, \nebula~computes summary statistics and the selection ratio $N_{\text{selected}}/N_{\text{total}}$. These signals serve different downstream purposes: selected values and extents constrain contextual retrieval, while the size and statistical characteristics of the selected region help determine the appropriate level of abstraction for annotation generation (\S\ref{sec:annotation_generation}). Thus, interaction complements rather than replaces conversational input: the utterance communicates what the analyst wants to know, while the visualization state helps establish what part of the data the request concerns.

Drag-and-drop provides a complementary mechanism for explicitly specifying a contextual source. Users can drag a document from the document view onto the visualization, causing that document and its provenance to be incorporated into subsequent retrieval and annotation generation (\textbf{DG4}, \textbf{DG6}). This interaction allows analysts to prioritize a source they consider relevant rather than relying exclusively on system-ranked retrieval.

Figure~\ref{fig:interaction} summarizes the supported interactions and their relationship to generated annotations. To keep the information passed to the LLM manageable, \nebula~limits serialized visualization and selection metadata to at most 40 representative items. This bound is a prototype configuration intended to avoid excessively long prompts, which can reduce effective use of contextual information~\cite{liu-etal-2024-lost}; it was not selected through a sensitivity analysis. The serialized interaction state, together with the user's utterance and conversation history, is passed to the retrieval and annotation modules described in the following sections.

\subsection{Retrieval Process}
\label{sec:retrieval}

\begin{figure*}[t] 
    \centering
    \includegraphics[width=\textwidth]{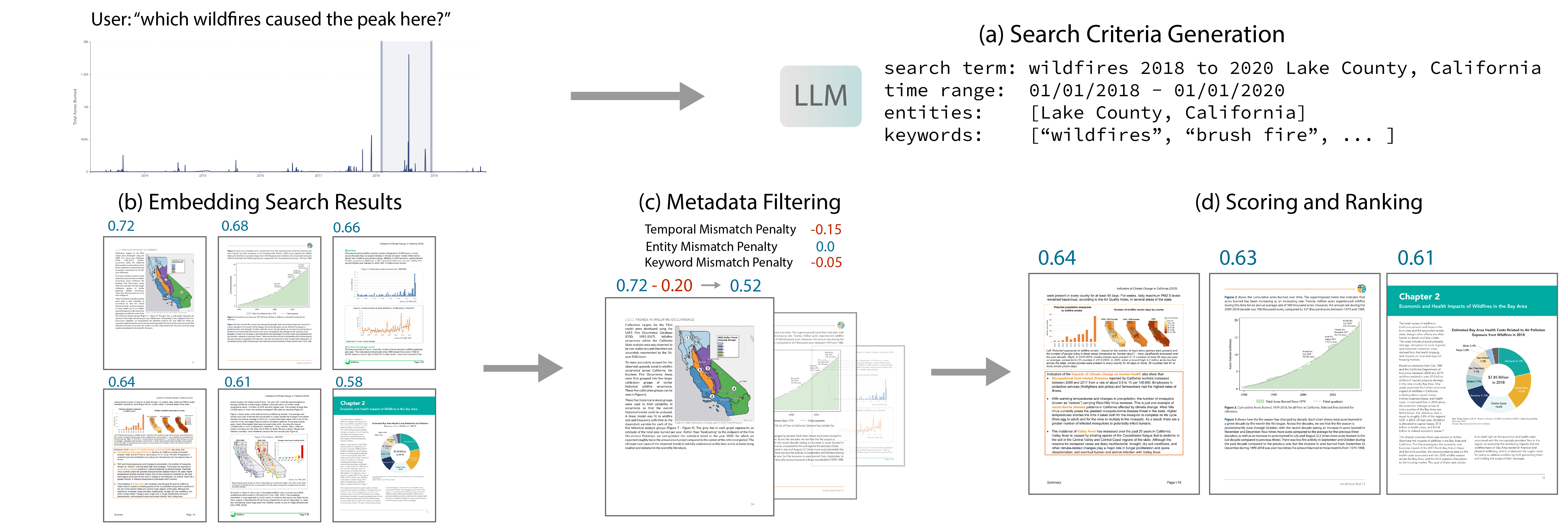}
    \caption{\nebula's interaction-conditioned retrieval pipeline. Given a user's utterance together with the current visualization state, interaction context, conversation history, and any drag-and-dropped document content, (a) the system constructs metadata-enriched search criteria, including semantic queries, keywords, named entities, and temporal constraints. (b) Candidate text partitions and visually rich document pages are retrieved by comparing these criteria against dense text and vision-language embeddings. (c) Candidate relevance is then adjusted using metadata and lexical signals to better align retrieved evidence with the user's analytical focus. (d) The resulting candidates are ranked and selected as grounding evidence for response and annotation generation.}
    \Description{A four-part diagram showing Nebula's interaction-conditioned retrieval pipeline. The process begins with a user's utterance together with the current visualization state, interaction context, conversation history, and any drag-and-dropped document content. From these inputs, the system constructs metadata-enriched search criteria, including semantic queries, keywords, named entities, and temporal constraints. Using these criteria, the system retrieves candidate text partitions and visually rich document pages by comparing them against dense text and vision-language embeddings. The relevance of the retrieved candidates is then adjusted using metadata and lexical signals to better align results with the analyst's current focus. Finally, the candidates are ranked and selected as grounding evidence for response generation and contextual
annotation generation.}
    \label{fig:retrieval}
\end{figure*}

Given a natural language utterance, \nebula's retrieval process is guided by both linguistic signals and the current visualization and interaction state (e.g., brushing time ranges, selecting marks, lassoing clusters, or dragging documents), enabling interaction-conditioned retrieval (\textbf{DG3}). At a high level, we employ a multi-stage retrieval pipeline that separates broad semantic candidate generation from analytical-context alignment. 

The pipeline first translates the user's utterance, visualization state, and interaction context into a structured criteria object (Figure~\ref{fig:retrieval}a) containing semantic queries, lexical terms, and metadata constraints (\textbf{DG1}, \textbf{DG2}). This intermediate representation provides a common interface between interaction and retrieval: different visualization interactions are translated into retrieval-relevant properties, such as selected entities or temporal ranges, rather than requiring retrieval rules specific to each interaction or chart type. The system then performs broad candidate retrieval using dense text and visual embeddings (Figure~\ref{fig:retrieval}b), followed by reranking using lexical and metadata alignment signals, including temporal ranges and named entities (Figure~\ref{fig:retrieval}c--d). We use this staged design because semantic similarity provides broad recall, while interaction-derived metadata and lexical signals provide more precise constraints on the analyst's current focus (\textbf{DG5}). The retrieval components themselves are modular; our contribution lies in how conversational and visualization context are translated into and combined within this retrieval process, rather than in a new general-purpose retrieval algorithm.

\pheading{Search Criteria Generation.} The pipeline begins by combining the user's utterance with the serialized visualization and interaction state described in \S\ref{sec:interface} to construct structured search criteria. The criteria include semantic queries for dense retrieval, lexical terms for sparse matching, and metadata constraints such as named entities, temporal ranges, and numeric values. Importantly, these constraints may originate from either language or interaction. For example, the utterance ``\textit{between 2020 and 2025}'' explicitly supplies a temporal constraint, whereas brushing the same interval on a line chart provides an equivalent constraint through visualization state. Similarly, ``\textit{only California}'' can identify a geographic entity linguistically, while selecting a California mark can provide that entity through interaction. When both sources are available, they jointly specify the object and scope of the request: language communicates what information the analyst seeks, while interaction helps identify which visual evidence the request concerns.

The resulting criteria object therefore acts as an abstraction between the interface and the retrieval implementation. Rather than defining separate retrieval procedures for clicking a bar, brushing a line, or lassoing a scatterplot, \nebula~maps the resulting interaction state into a shared set of searchable constraints. This design allows additional interaction types or visual representations to participate in retrieval insofar as their state can be expressed through semantic, lexical, or metadata criteria. The criteria provide the initial specification of analytical focus used during candidate retrieval and subsequent reranking (\textbf{DG1}, \textbf{DG2}).

\pheading{Semantic Search.} 
Given the structured search criteria, \nebula~first performs dense semantic retrieval to generate a broad candidate set. We use semantic similarity at this stage because it can recover conceptually related passages even when the terminology in the user's request differs from that used in the document corpus~\cite{reimers2019sentence}. The goal of this stage is therefore recall rather than final relevance: semantic retrieval identifies potentially useful evidence, while interaction-derived metadata and lexical signals are applied subsequently to distinguish candidates that better match the analyst's current focus.

Each semantic subquery is embedded in the corresponding text and vision embedding spaces and compared against the indexed representations. For textual partitions, \nebula~uses L2-normalized embeddings with FAISS~\cite{johnson2019faiss} and inner-product similarity, which is equivalent to cosine similarity after normalization. Visual queries are similarly compared against page-level vision-language representations. Because the textual and visual indices represent different retrieval units, the system searches them independently and merges their candidates downstream. Duplicate textual candidates referring to the same document, page, and partition can be consolidated while retaining their highest semantic similarity score.

To reduce the likelihood that potentially relevant evidence is eliminated before contextual constraints are considered, \nebula~over-fetches from both indices, retrieving up to 180 text partitions and 30 visually represented pages before reranking. These values were chosen to provide a sufficiently broad candidate pool while keeping downstream reranking tractable; they are prototype configuration parameters rather than values optimized through a sensitivity analysis. This design is particularly important because semantic relevance alone may not capture constraints supplied by visualization interaction. For example, the query ``\textit{wildfires 2018 to 2020 Lake County, California}'' may retrieve semantically related maps, water-use reports, and economic-impact analyses, including documents whose content falls outside the selected time interval or geographic focus (Figure~\ref{fig:retrieval}b).

We therefore deliberately separate candidate generation from contextual alignment. Dense retrieval provides broad semantic coverage, after which the reranking stage incorporates temporal, entity, and lexical alignment to prioritize evidence consistent with the user's utterance and visualization state. This staged architecture also keeps the dense retriever modular: more recent embedding models or alternative vector-search implementations can replace the current encoder and index without changing how interaction-derived constraints are represented or applied downstream.

\pheading{Metadata-Aware Reranking and Penalty Computation.} Semantic similarity captures broad topical relevance but may not reflect the entities, terminology, or temporal scope specified by the user's utterance and
visualization state. We therefore rerank candidates using three complementary signals: keywords, named entities, and temporal ranges. These map naturally to analytical context: keywords capture topic, entities represent categorical or geographic focus, and temporal ranges can arise from either language or brushed intervals.

For retrieval candidate $d$, let $K_d$ and $E_d$ denote its indexed keywords and entities, and $T_d=[t_d^s,t_d^e]$ its temporal coverage. Query criteria are
$K_q$, $E_q$, and $T_q=[t_q^s,t_q^e]$. Penalties are applied only when the corresponding criterion is present:

\[
P_k =
\begin{cases}
\alpha \frac{|K_q \setminus K_d|}{|K_q|}, & |K_q|>0\\
0, & \text{otherwise,}
\end{cases}
\qquad
P_e =
\begin{cases}
\beta \frac{|E_q \setminus E_d|}{|E_q|}, & |E_q|>0\\
0, & \text{otherwise.}
\end{cases}
\]

Keyword mismatch receives a smaller penalty because semantically related
documents may use different terminology, whereas entity mismatch more directly
indicates disagreement with the analyst's specified focus.

For temporal alignment, interval distance is zero when query and document ranges
overlap and otherwise equals the distance between their nearest boundaries:

\[
\Delta(T_q,T_d) =
\begin{cases}
0, & T_q \cap T_d \neq \emptyset,\\
t_d^s-t_q^e, & t_q^e < t_d^s,\\
t_q^s-t_d^e, & t_d^e < t_q^s.
\end{cases}
\]

We then apply

\[
P_t = \gamma \left(1-e^{-\lambda \Delta(T_q,T_d)}\right),
\]

which penalizes increasingly distant intervals without imposing a hard cutoff,
allowing nearby events to remain potentially relevant.

Let $D_q=\{q_1,\ldots,q_m\}$ denote the set of semantic
subqueries generated from the structured search criteria.
For a retrieval candidate $d$, we define its semantic
similarity as the maximum similarity across these subqueries:

\[
\operatorname{Sim}(D_q,d)=
\max_{q_i\in D_q}\operatorname{sim}(q_i,d),
\]

where $\operatorname{sim}(q_i,d)$ denotes the similarity
between the subquery and candidate in the corresponding
textual or visual embedding space.

The final reranking score is

\[
S(d)=\operatorname{Sim}(D_q,d)-(P_k+P_e+P_t).
\]

Thus, metadata acts as a soft reranking signal rather than a hard filter: semantically strong candidates can survive partial mismatch, while those better aligned with the user's entities or temporal focus are ranked higher
(\textbf{DG2}, \textbf{DG5}). Figure~\ref{fig:retrieval}c illustrates this adjustment.

\rev{In the current prototype, we use $\alpha=0.20$, $\beta=0.75$, $\gamma=1.00$, and $\lambda=0.10$ per day. Keyword mismatch is weighted less because lexical variation is common, while entity and temporal alignment more directly encode analytical scope. During prototype development, we qualitatively calibrated the reranking weights and candidate limits by inspecting retrieval results across a set of development queries, balancing semantic relevance with alignment to the analyst's current focus. These settings were not systematically optimized and should therefore be viewed as prototype configuration choices rather than validated retrieval parameters. Future work could examine the sensitivity of retrieval quality to these weights and thresholds and compare alternative weighting schemes or learned rerankers without changing the interaction-to-retrieval architecture.}

\pheading{Ranking and Selection.}
Candidates are ranked by their adjusted scores, and approximately the top third are retained (typically 60 text partitions and 10 visual pages). We retain a broader set of text partitions than visual pages because page-level multimodal processing is more computationally expensive. These thresholds are prototype configuration choices intended to preserve sufficient evidence for synthesis while bounding downstream processing; they were not optimized through a sensitivity analysis.

We separate downstream processing into two stages. (1) \textit{Selection.} The retained candidates are evaluated against the current analytical context, including the user utterance, visualization and interaction state, conversation history, and any user-selected documents to identify the evidence most relevant to the current request. Selected sources are surfaced with concise summaries, allowing users to inspect supporting material before or alongside generation (\textbf{DG5}, \textbf{DG6}). (2) \textit{Synthesis.} The selected evidence is combined with the current chart and interaction context to generate a consolidated response and visualization annotations. Retrieved sources are also grouped by topic to support structured exploration while preserving links to the underlying documents (\textbf{DG4}).

Separating selection from synthesis serves two purposes: it narrows the evidence provided to the generation stage and allows retrieved sources to be surfaced progressively rather than waiting for the final response. The synthesis component receives the selected evidence and summaries together with the chart state, interaction state, conversation history, and any pinned document pages. The resulting evidence set also serves as input to the annotation-generation process.

\subsection{Annotation Generation Process}
\label{sec:annotation_generation}

\begin{figure}[ht]
    \centering
    \includegraphics[width=.6\columnwidth]{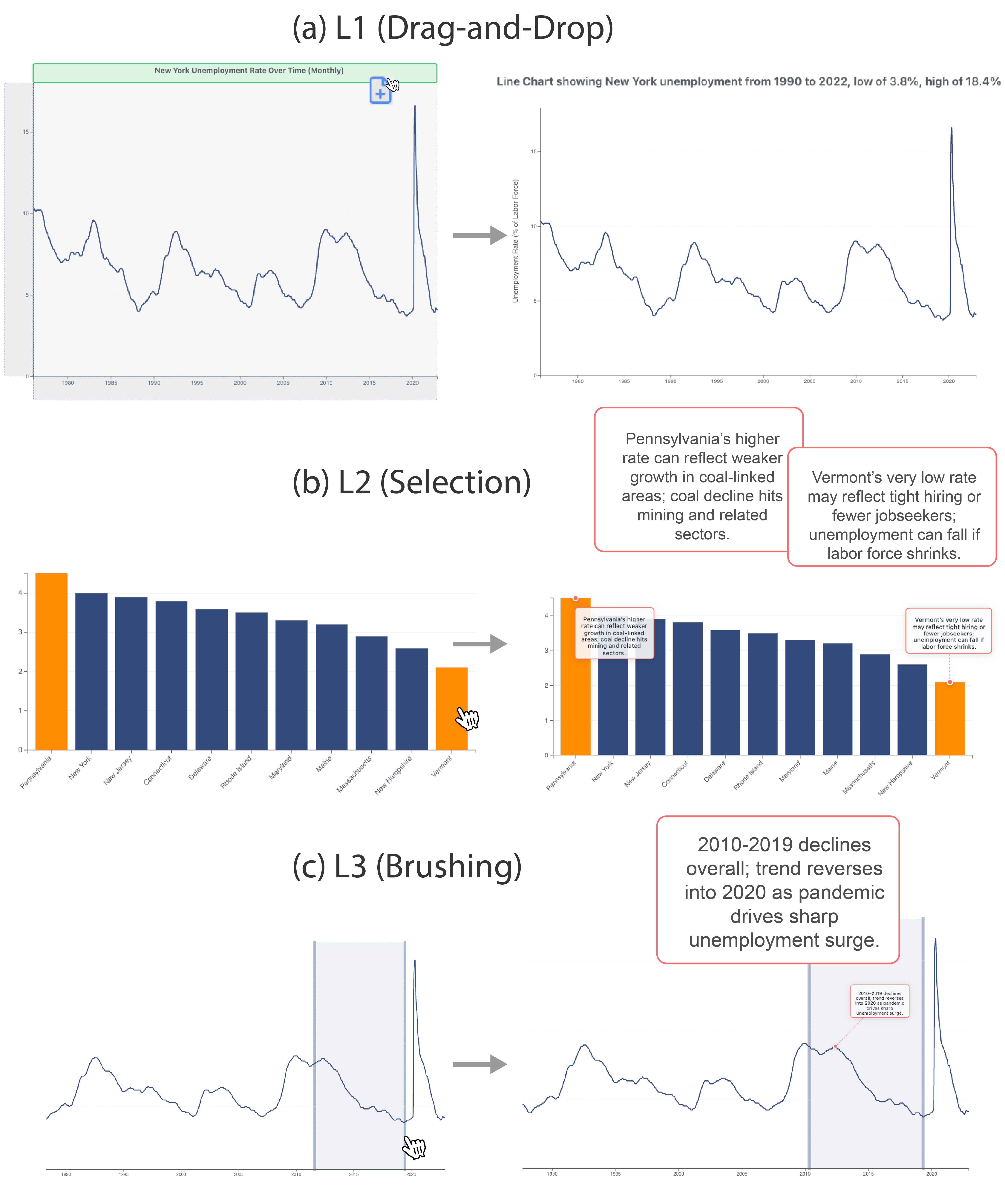} 
\caption{Interaction modalities and adaptive annotation generation in \nebula. 
(a) Dragging a document onto a structural chart element, such as the title or an axis, can produce an L1 annotation describing the visualization and its data range. 
(b) Selecting individual marks on a bar chart can produce an L2 annotation describing or comparing specific values. 
(c) Brushing a broader region of a line chart can produce an L3 annotation characterizing a higher-level pattern or trend. 
The semantic level of an annotation is determined jointly by the interaction target and scope, the user's query, the visualization state, and retrieved document context; drag-and-drop interactions can therefore yield annotations at different levels depending on where a document is placed. Annotation callouts in (b) and (c) are offset for readability.}
\Description{Three panels illustrate how different visualization interactions influence annotation scope in Nebula. Panel (a) shows a document being dragged onto a structural chart element, producing an L1 annotation about the visualization and its data range. Panel (b) shows selected bars accompanied by an enlarged L2 annotation describing specific data values and comparisons. Panel (c) shows a brushed interval on a line chart accompanied by an enlarged L3 annotation describing a broader trend. The examples illustrate how the interaction target and selection scope guide the semantic granularity of contextual annotations.}
    \label{fig:interaction}
\end{figure}

\nebula~generates document-grounded annotations by combining the current visualization, user interaction state, and retrieved evidence, supporting contextual information within the analytical workflow (\textbf{DG1}) and associating that context with specific visual elements (\textbf{DG2}). The annotation framework draws on Lundgard and Satyanarayan's semantic-level taxonomy~\cite{2022-vis-text-model}, which distinguishes descriptions of visual encodings (L1), individual values and comparisons (L2), patterns and trends (L3), and contextual interpretations beyond the visualization itself (L4). We use these levels as a vocabulary for controlling annotation scope and abstraction rather than as a deterministic classification scheme. In particular, document-grounded information can augment annotations at any visual scope with L4-level context.

The central design principle is that interaction provides evidence about \textit{what part of the visualization} the analyst wants contextualized, while the interaction scope helps determine \textit{how abstract} the resulting description should be (\textbf{DG3}). Selecting an individual mark or narrow region generally motivates a value-level description (L2), whereas selecting a larger cluster or temporal interval motivates a pattern-level description (L3). Interactions with structural chart elements, such as a title or axis, can instead elicit chart-level descriptions (L1). These mappings are intentionally coarse: the system does not infer semantic level from interaction type alone, but considers the selected extent, number and proportion of selected marks, mark type, encoded fields, and statistics computed over the selected subset.

\begin{algorithm}
\caption{Interaction-Based Annotation Selection}
\label{alg:routing}
\begin{algorithmic}[1]
\State \textbf{Input:} Visualization state $S$, User query $Q$, Retrieved docs $D_{ret}$, Interaction region $R$, Dropped docs $D_{drop}$
\State \textbf{Output:} Generated Annotations $A$
\vspace{0.5em}
\State $\text{dropped\_items} \gets |D_{drop}| > 0$
\vspace{0.5em}
\State \Comment{Select prompt template based on interaction region}
\If{$R$ is ``title''}
    \State \Comment{L1-based annotations}
    \State $P \gets \text{Prompt}_{L1\_title}$
\ElsIf{$R$ is ``axis''}
    \State $P \gets \text{Prompt}_{L1\_axis}$
\ElsIf{$R = \text{``data space''} \lor \text{dropped\_items}$}
    \State \Comment{L2/L3-based annotations}
    \State $P \gets \text{Prompt}_{L2/3}$
\Else
    \State \Comment{No explicit interaction; rely on utterance}
    \State $P \gets \text{Prompt}_{implicit}$
\EndIf
\vspace{0.5em}
\State \Comment{Build comprehensive prompt context}
\State $C \gets P\text{.build\_context}(S, Q, D_{ret}, R, D_{drop})$
\vspace{0.5em}
\State \Comment{Generate final annotations via LLM}
\State \Return $\text{LLM}(C)$
\end{algorithmic}
\end{algorithm}

Algorithm~\ref{alg:routing} operationalizes this process by routing interaction state to prompt templates representing different levels of visual abstraction. The procedure first determines whether the interaction targets a structural element or the visualization's data space and whether a document has been explicitly introduced through drag-and-drop. Structural interactions use an L1-oriented template (Figure~\ref{fig:interaction}a), whereas selections and document drops within the data space use a value- or pattern-oriented template (Figure~\ref{fig:interaction}b,c). The latter does not deterministically choose between L2 and L3. Instead, the prompt includes the selected tuples or extent, mark type, encoded fields, selection cardinality, selection ratio, and chart-specific statistics, allowing the LLM to determine whether a localized comparison or broader pattern description is appropriate.

The annotation prompt then combines five sources of context: the user's utterance, current visualization specification, structured interaction state, retrieved document evidence, and any explicitly selected document. Chart-specific statistics provide a compact description of the visual evidence under examination; for example, the system supplies extrema or trend information for line charts and outlier or regression information for scatter plots. These statistics do not themselves determine the interpretation. Rather, they help the model describe the selected visual pattern accurately, while retrieved documents provide contextual evidence that can extend the annotation beyond what is observable in the data. The generated annotation therefore combines a description appropriate to the selected visual scope with source-grounded contextual information when available.

There is no separate L4 routing branch. Instead, L4 information enters through retrieved document evidence and can augment annotations generated at different visual scopes. For example, a selected bar may yield an L2 description of its value together with document-grounded context about a relevant event, while a brushed temporal interval may yield an L3 description of the trend augmented with contextual information associated with that period. This design separates the \textit{visual scope} of an annotation from the \textit{external context} used to enrich it.

When no explicit interaction is present, \nebula~uses the user's utterance together with chart-level features to identify candidate regions for annotation. The current prototype uses chart-specific heuristics, including extrema for bar charts, peaks and troughs for line charts, and candidate outliers for scatter plots. These heuristics provide possible visual referents rather than fixed explanations and remain conditioned on the user's query. Extending annotation generation to additional chart types would require defining the visual features and interaction state relevant to those representations, while the higher-level routing and prompt construction remain unchanged.

The current routing procedure is therefore a prototype instantiation of a broader strategy for adapting annotation scope to visual focus. It was designed for interpretability and predictable behavior rather than as a learned semantic-level classifier. Alternative routing mechanisms, including learned models, could replace these heuristics without changing the downstream representation of visualization state, retrieved evidence, or document provenance. This separation allows \nebula~to retain user-visible grounding and source attribution while supporting future extensions to richer visualizations and interaction techniques (\textbf{DG4}, \textbf{DG6}).

\begin{figure}[ht]
    \centering
    \includegraphics[width=.7\linewidth]{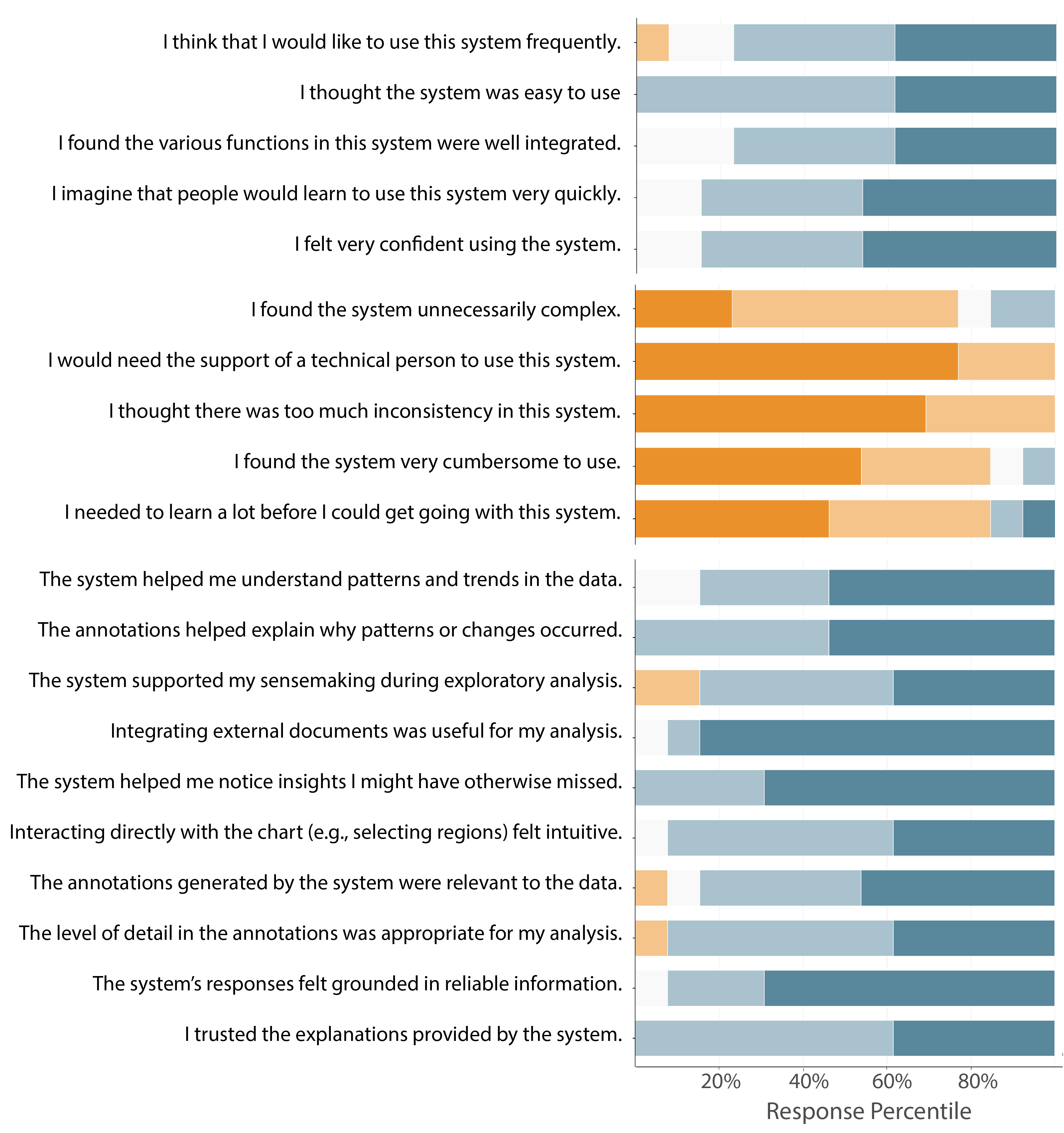}
    \caption{Distribution of responses to the post-study questionnaire, including SUS and \nebula-specific items. The mean SUS score was $82.5$. Responses are encoded using a diverging color scale from Strongly Disagree (\textcolor[HTML]{FF991C}{\textbf{orange}}) to neutral (white) and Strongly Agree (\textcolor[HTML]{4E79A7}{\textbf{blue}}). Across participants, positive agreement is concentrated on statements related to ease of use, learnability, and usefulness of contextual annotations, while disagreement is primarily observed on negatively worded statements (e.g., complexity and need for support).}
    \Description{A diverging stacked bar chart showing the distribution of questionnaire responses from 12 participants across SUS and Nebula-specific items. Each horizontal bar represents a questionnaire statement, with disagreement shown in orange, neutral responses in white, and agreement in blue. Participants generally agreed with positively worded statements concerning ease of use, learnability, and the usefulness of contextual annotations. Responses to negatively worded statements concerning complexity and the need for technical support predominantly indicate disagreement. The mean System Usability Scale score was 82.5.}
    \label{fig:susresponses}
\end{figure}

%% file: tex/06_evaluation.tex
We conducted a preliminary think-aloud evaluation to examine how \nebula~supports analysts in incorporating document-based context during EDA. The study combined guided and open-ended tasks to investigate interaction usability, participants' use of retrieved context, and its perceived analytical utility. Our evaluation focused on the interaction experience and participants' use of contextual evidence rather than benchmarking retrieval accuracy or assessing the correctness of generated explanations.

Following a pilot with two participants, we recruited 12 data practitioners ($P'1$--$P'12$) through a visual analytics mailing list; none had participated in the formative study. Participants had experience with tools including Tableau, Power BI, and Python-based workflows. Remote sessions lasted approximately one hour, were moderated by two researchers, and were recorded with accompanying moderator notes.

We used two structured datasets: California wildfires~\cite{calfire2024perimeters} for guided tasks and U.S. unemployment~\cite{bls2026unemployment} for open-ended exploration. These were paired with a fixed corpus of $83$ contextual documents spanning more than $2200$ pages: $74$ PDFs and $9$ PowerPoint files. Sources included public-sector reports ($n=39$), research-university publications ($n=17$), public-policy reports ($n=15$), fact sheets ($n=7$), news articles ($n=3$), and industry reports ($n=2$). We used convenience sampling to select topically relevant sources from institutions we considered reputable. All participants used the same pre-indexed corpus; they did not discover or curate sources during the study.

\subsection{Methodology}

Each session consisted of four phases.

\pheading{Introduction ($\sim$10 minutes).}
Participants completed a background questionnaire, viewed a demonstration of \nebula, and were introduced to the study scenario. They were told that the system searched the fixed study corpus rather than the open web.

\pheading{Guided Exploration ($\sim$20 minutes).}
Using the wildfire dataset, participants completed structured tasks involving visualization generation, mark and region selection, follow-up questions, retrieved documents, and contextual annotations. Example questions included ``\textit{What caused fires in these counties?}'' and ``\textit{Is there a relationship between wind speed and the size of the fire?}'' The tasks provided a common introduction to the system's core interaction techniques.

\pheading{Open-ended Analysis ($\sim$20 minutes).}
Participants then explored the U.S. unemployment dataset using their own questions, system-suggested queries, and visualization or document interactions. This phase examined how they incorporated contextual evidence during less constrained analysis.

\pheading{Post-Study Discussion and Questionnaire ($\sim$10 minutes).}
A semi-structured interview probed the usefulness of retrieved documents and annotations, the role of visualization interaction, concerns about system-surfaced context, and comparisons with existing workflows. Questions about trust captured participants' perceptions rather than retrieval or annotation correctness. Participants then completed the System Usability Scale (SUS)~\cite{sus_scale} and system-specific questions.

\pheading{Analysis.}
Think-aloud and interview data were analyzed using inductive coding followed by affinity analysis. Recurring behaviors, benefits, breakdowns, and concerns were consolidated into higher-level themes through discussion between the researchers. We report participant counts to indicate theme prevalence and report SUS scores descriptively.

\rev{In addition to identifying recurring themes, we examined within-session sequences to characterize how participants refined questions and selections, followed up on retrieved context, redirected system focus, and questioned the relevance of surfaced evidence over the course of an analysis.}

Study materials, datasets, documents, and questionnaires are provided in the supplementary material.

\subsection{Results and Discussion}

\rev{Across 12 participants, our findings provide preliminary evidence of how \nebula~was used to connect visual observations with document-based context. The system received a mean SUS score of $82.5$, indicating high perceived usability. Figure~\ref{fig:susresponses} shows the item-level response distribution for the SUS and \nebula-specific questionnaire items; the complete questionnaire is provided in the supplementary material.}

\pheading{Value of Contextualized Visual Analytics.}
Nine of 12 participants reported that their existing workflows require manually searching for external information, while eight valued having information beyond the focal dataset available alongside the visualization. $P'5$ noted that \nebula~``\textit{successfully extracted context... not just in the uploaded CSV},'' and $P'9$ valued combining ``\textit{expert opinion and context with data}.'' Six participants particularly appreciated less obvious contextual factors, such as the ``\textit{less obvious causes of spikes}'' described by $P'7$.

\pheading{Visual Selection Scoped Follow-Up Questions.}
Ten participants highlighted the coupling of visualization interaction and natural language, and nine valued selecting chart elements before asking follow-up questions. As $P'8$ explained, ``\textit{I'll click these and then ask what caused fires in these counties}.'' Nine participants preferred using visualization interaction to scope contextual retrieval over issuing standalone utterances. These accounts suggest that selection helped establish the referent and scope of a request, but do not establish that interaction is more expressive than language or improves retrieval accuracy.

\pheading{Context Supported Hypothesis Formation and Interpretation.}
Eight participants described using retrieved documents to generate or refine hypotheses, often moving from describing a pattern toward considering possible explanations. One participant described this as being able to ``\textit{start thinking about why something is happening, not just what is happening}.'' These explanations remained hypotheses rather than established causal relationships. Six participants also used documents and annotations to construct broader interpretations; $P'5$ described this as helping ``\textit{piece together a story around the data}.''

\begin{table*}[t]
\caption{Illustrative workflow episodes showing how participants refined, followed, redirected, or questioned system-provided context during the evaluation. Entries paraphrase moderator notes rather than verbatim quotations.}
\label{tab:workflow_episodes}
\small
\begin{tabular}{@{}p{0.17\textwidth}p{0.12\textwidth}p{0.62\textwidth}@{}}
\toprule
Analytical move & Participant & Observed episode \\
\midrule
Refining scope & $P'6$ &
Narrowed a brushed interval to one wildfire peak after a broader
annotation lacked the detail sought. \\
Document use & $P'8$ &
Found no industry field in the unemployment CSV and dragged an
industry report onto a chart peak. \\
Following an annotation & $P'9$ &
Reported that an automatic annotation anticipated a question about
one state's high unemployment, then selected low-unemployment
states for a contrasting follow-up question. \\
Overriding system focus & $P'10$ &
Selected points in the main scatterplot cluster after questioning
whether the automatically highlighted outlier was useful. \\
Questioning relevance & $P'1$ &
Noted COVID-19 context for a weather-event question and had
difficulty tracing annotations to supporting documents. \\
Uneven document coverage & $P'5$ &
When asking about wildfires and unemployment together, noticed
that retrieved documents emphasized wildfires more than
unemployment. \\
\bottomrule
\end{tabular}
\end{table*}

\pheading{Iterative Exploration Between Data and Context.}
Eight participants alternated between examining visual patterns and consulting retrieved documents, revising selections or questions as new information emerged. $P'8$ described this workflow as ``\textit{I'll look at something interesting here, ask about it, and then go back to the chart to see if that explanation makes sense}.''

\rev{Beyond this back-and-forth, participants' analytical paths evolved through several recurring moves. Participants refined the scope of selections when initial contextualization was too broad, used annotations or retrieved documents to motivate follow-up questions, and redirected the system when automatically surfaced visual features did not match their interests. Participants also questioned the relevance or coverage of retrieved evidence, indicating that contextualization sometimes became an object of inspection rather than simply an input to subsequent analysis.}

Table~\ref{tab:workflow_episodes} illustrates how participants refined, followed, or questioned system-provided context during the guided and open-ended tasks. \rev{Participants did not uniformly accept system-surfaced context. Some questioned whether retrieved evidence was relevant to the question at hand or noticed uneven coverage across topics. For example, $P'1$ questioned the relevance of surfaced COVID-19 context and had difficulty tracing annotations to supporting documents, while $P'5$ observed that retrieved evidence emphasized wildfire context more strongly than unemployment when considering both topics. Overall, participants valued integrating document evidence with visual exploration and used it to interpret observations and develop follow-up hypotheses.}

%% file: tex/07_limitations.tex
While our findings suggest that integrating document-based context into visual analytics can support interpretation and hypothesis formation, the current prototype and evaluation have several limitations.

\nebula~focuses on a deliberately scoped visual analytics setting. The current prototype operates on structured CSV data, generates a single visualization at a time, and supports bar, line, and scatter plots together with a limited set of transformations. Its retrieval and annotation mechanisms are therefore instantiated for these visual structures. Extending the approach to richer visualizations, coordinated views, spatial displays, and more complex transformations would require additional representations of visualization state, interaction scope, and chart-specific features. The system currently represents visual evidence through structured data, encodings, selections, and derived statistics rather than directly reasoning over the rendered visualization. While this representation captures features such as spikes, clusters, and outliers through predefined statistics, future systems could incorporate chart images or richer visual representations to more closely reflect analysts' perceptual focus during retrieval and contextualization.

Our evaluation focused primarily on the interaction experience and perceived analytical utility rather than a systematic assessment of the correctness, consistency, or retrieval quality of \nebula's outputs. As with other retrieval-augmented systems, retrieved documents may vary in relevance, and generated annotations may occasionally omit qualifications or introduce interpretations that warrant further scrutiny. In particular, temporal or semantic association between a document and an observed pattern should not be interpreted as evidence of causality. Source-grounded context in \nebula~is intended to support analyst interpretation and hypothesis formation rather than establish causal explanations. Future work could complement user-centered evaluation with more targeted assessments of retrieval precision and recall, annotation faithfulness, consistency across repeated queries, and failure modes across indexing, retrieval, and generation. \rev{We did not compare interaction-conditioned retrieval against a baseline that serializes the same visualization state into a textual query for a conventional RAG pipeline; such a comparison would be needed to determine whether \nebula's interaction-conditioned architecture offers a retrieval benefit over conventional RAG.} Comparisons with newer embedding models, learned rerankers, and alternative retrieval configurations could further clarify how implementation choices affect system performance.

\nebula~also assumes a pre-indexed document corpus. Participants used the same researcher-curated collection and were not responsible for discovering, evaluating, or assembling source material. \rev{This controlled setup allowed us to focus on how analysts interact with retrieved context but omits a substantial component of real-world contextual analysis. Because the corpus was selected for topical relevance, the evaluation did not systematically expose participants to irrelevant, outdated, contradictory, or low-credibility sources. Real-world deployments would therefore need mechanisms for communicating source disagreement, recency, and credibility, as well as supporting analysts in rejecting or deprioritizing questionable evidence.} As $P'3$ described, they would typically ``\textit{go online and look for reports or news to explain what I'm seeing}.'' Future systems could support corpus construction through user-managed knowledge collections or retrieval from broader repositories, while introducing mechanisms for source selection, freshness, credibility assessment, and user validation.

The current system operates on one focal dataset at a time. Participants described workflows that combine multiple datasets or compare signals across domains; $P'2$, for example, reported using ``\textit{different datasets to compare trends across different factors}.'' Supporting such workflows would require identifying relationships across datasets, resolving heterogeneous schemas and semantics, and maintaining provenance as data and contextual evidence are combined. Additional agentic approaches could assist with these operations, while introducing challenges around transparency, verification, and user control.

\rev{The study itself was short-term and conducted with 12 participants in a controlled setting. The guided and open-ended tasks allowed us to observe how participants incorporated contextual evidence, but do not capture sustained investigative workflows, changes in reliance over time, or how analysts revisit and communicate contextualized findings. Because the tasks were exploratory and were not scored against objective analytical outcomes, the study does not establish whether contextualization improved task completion, decision quality, or goal attainment. Four participants described longer investigative processes; as $P'9$ noted, they would ``\textit{keep digging into different sources over time to understand the full picture}.'' Longer-term deployments using analysts' own datasets and document collections are needed to examine how contextual evidence is accumulated, revisited, updated, and shared under more realistic analytical conditions, as well as how users calibrate reliance on system-generated contextualization through repeated use.}

Provenance can also be strengthened at the level of individual annotations and claims. \nebula~provides clickable citations from conversational responses to supporting document pages, but synthesized annotations may draw on multiple sources without exposing a fine-grained correspondence between each generated claim and its supporting evidence. $P'7$ emphasized this need: ``\textit{I'd want to know where this is coming from, especially if I'm using it to support a claim}.'' Future designs could provide claim-level citations, interactive links to supporting passages, evidence drill-down, and representations of agreement or conflict across retrieved sources. Such mechanisms could preserve the immediacy of in situ contextualization while making the evidence easier to inspect and verify.

%% file: tex/08-conclusion.tex
In this paper, we introduce \nebula, a mixed-initiative visual analytics system for aligning document-based context with an analyst's evolving focus during exploratory data analysis. Informed by a formative study, \nebula~combines natural language utterances with visualization state and direct interaction as complementary signals for specifying analytical focus, retrieving relevant document evidence, and generating contextual annotations associated with the visual elements under examination. A preliminary user evaluation with 12 data practitioners suggests that participants valued this integration and used retrieved context to interpret observations, formulate possible explanations, and develop follow-up hypotheses. The evaluation also surfaced important design considerations around grounding, provenance, information prioritization, and user control. More broadly, this work highlights an intelligent-interface challenge for future analytical systems: how to connect structured data with heterogeneous contextual information while preserving the analyst's ability to inspect, interpret, and validate the evidence supporting an emerging analysis.

%% file: main.bib
@String{Computing = "Computing" }

@String{Computer = "{IEEE} Computer" }

@String{Springer = "Springer-Verlag" }

@inproceedings{faysse2025colpali,
  title     = {{ColPali: Efficient Document Retrieval with Vision Language Models}},
  author    = {Faysse, Manuel and Sibille, Hugues and Wu, Tony and Omrani, Bilel and Viaud, Gautier and Hudelot, C{\'e}line and Colombo, Pierre},
  booktitle = {The Thirteenth International Conference on Learning Representations (ICLR)},
  year      = {2025},
  doi       = {10.48550/arXiv.2407.01449},
  url       = {https://openreview.net/forum?id=ogjBpZ8uSi}
}

@INPROCEEDINGS{BlendedRAG2024,
  author={Sawarkar, Kunal and Mangal, Abhilasha and Solanki, Shivam Raj},
  booktitle={International Conference on Multimedia Information Processing and Retrieval}, 
  title={{Blended RAG: Improving RAG (Retriever-Augmented Generation) Accuracy with Semantic Search and Hybrid Query-Based Retrievers}}, 
  year={2024},
  pages={155-161},
  doi={10.1109/MIPR62202.2024.00031}}

@article{Chat2Data,
author = {Zhao, Xinyang and Zhou, Xuanhe and Li, Guoliang},
title = {{Chat2Data: An Interactive Data Analysis System with RAG, Vector Databases and LLMs}},
year = {2024},
publisher = {VLDB Endowment},
volume = {17},
number = {12},
issn = {2150-8097},
doi = {10.14778/3685800.3685905},
journal = {Proc. VLDB Endow.},
pages = {4481–4484},
numpages = {4}
}

@INPROCEEDINGS{MetaGenRAG,
author = {Sawarkar, Kunal and Solanki, Shivam and Mangal, Abhilasha},
year = {2025},
title = {{MetaGen Blended RAG: Higher Accuracy for Domain-Specific Q\&A Without Fine-Tuning}},
doi = {10.48550/arXiv.2505.18247}
}

@article{2022-vis-text-model,
  title   = {{Accessible Visualization via Natural Language Descriptions: A Four-Level Model of Semantic Content}},
  author  = {Alan Lundgard and Arvind Satyanarayan},
  journal = {IEEE Transactions on Visualization \& Computer Graphics},
  year    = {2022},
  doi     = {10.1109/TVCG.2021.3114770},
  url     = {https://vis.csail.mit.edu/pubs/vis-text-model}
}

@article{strikingBalance,
author = {Stokes, Chase and Setlur, Vidya and Cogley, Bridget and Satyanarayan, Arvind and Hearst, Marti},
year = {2022},
pages = {1-11},
title = {{Striking a Balance: Reader Takeaways and Preferences when Integrating Text and Charts}},
journal = {IEEE Transactions on Visualization and Computer Graphics},
doi = {10.1109/TVCG.2022.3209383}
}

@article{talk2Data,
author = {Guo, Yi and Shi, Danqing and Guo, Mingjuan and Wu, Yanqiu and Cao, Nan and Chen, Qing},
title = {{Talk2Data: A Natural Language Interface for Exploratory Visual Analysis via Question Decomposition}},
year = {2024},
issue_date = {June 2024},
publisher = {Association for Computing Machinery},
address = {New York, NY, USA},
volume = {14},
number = {2},
issn = {2160-6455},
url = {https://doi.org/10.1145/3643894},
doi = {10.1145/3643894},
journal = {ACM Transactions on Interactive Intelligent Systems},
articleno = {8},
numpages = {24}
}

@inproceedings{dataTone,
author = {Gao, Tong and Dontcheva, Mira and Adar, Eytan and Liu, Zhicheng and Karahalios, Karrie G.},
title = {{DataTone: Managing Ambiguity in Natural Language Interfaces for Data Visualization}},
year = {2015},
isbn = {9781450337793},
publisher = {Association for Computing Machinery},
address = {New York, NY, USA},
url = {https://doi.org/10.1145/2807442.2807478},
doi = {10.1145/2807442.2807478},
booktitle = {ACM Symposium on User Interface Software \& Technology},
pages = {489–500},
numpages = {12},
location = {Charlotte, NC, USA},
series = {UIST '15}
}

@inproceedings{eviza,
author = {Setlur, Vidya and Battersby, Sarah E. and Tory, Melanie and Gossweiler, Rich and Chang, Angel X.},
title = {{Eviza: A Natural Language Interface for Visual Analysis}},
year = {2016},
publisher = {Association for Computing Machinery},
doi = {10.1145/2984511.2984588},
booktitle = {Annual Symposium on User Interface Software and Technology},
pages = {365–377},
numpages = {13},
location = {Tokyo, Japan},
series = {UIST '16}
}

@misc{spacy,
  title = {{spaCy: Industrial-strength Natural Language Processing in Python}},
  year = {2025},
  note = {\url{https://spacy.io/}}
}

@article{johnson2019faiss,
  author  = {Johnson, Jeff and Douze, Matthijs and J{\'{e}}gou, Herv{\'{e}}},
  title   = {{Billion-Scale Similarity Search with GPUs}},
  journal = {IEEE Transactions on Big Data},
  year    = {2021},
  volume  = {7},
  number  = {3},
  pages   = {535--547},
  doi     = {10.1109/TBDATA.2019.2921572}
}

@misc{tableau,
  title        = {{Tableau Desktop}},
  author       = {{Tableau Software, LLC}},
  organization = {Salesforce, Inc.},
  year         = {2026},
  howpublished = {\url{https://www.tableau.com}},
  note         = {Accessed: 2026-03-31}
}

@misc{powerbi,
  title        = {{Microsoft Power BI}},
  author       = {{Microsoft Corporation}},
  year         = {2026},
  howpublished = {\url{https://powerbi.microsoft.com}},
  note         = {Accessed: 2026-03-31}
}

@misc{watsonanalytics,
  title  = {{IBM Watson Analytics}},
  author = {{IBM Corporation}},
  year   = {2026},
  howpublished = {\url{https://www.ibm.com/watson-analytics}},
  note   = {Accessed: 2026-03-31}
}

@inproceedings{yu2025visrag,
  title = {{VisRAG: Vision-Based Retrieval-augmented Generation on Multi-Modality Documents}},
  author = {Yu, Shi and Tang, Chaoyue and Xu, Bokai and Cui, Junbo and Ran, Junhao and Yan, Yukun and Liu, Zhenghao and Wang, Shuo and Han, Xu and Liu, Zhiyuan and Sun, Maosong},
  booktitle = {International Conference on Learning Representations (ICLR)},
  year = {2025},
  url = {https://openreview.net/forum?id=zG459X3Xge},
  doi = {10.48550/arXiv.2410.05193}
}

@misc{paruchuri2024marker,
  author       = {Paruchuri, Vikrant},
  title        = {{Marker: A Pipeline of Deep Learning Models that Convert PDF to Markdown, JSON, and HTML}},
  year         = {2024},
  howpublished = {GitHub Repository, \url{https://github.com/datalab-to/marker}},
  note         = {Accessed: 2026-03-31}
}

@misc{openai2025gpt52,
  author       = {{OpenAI}},
  title        = {{Introducing GPT-5.2}},
  howpublished = {OpenAI Blog, \url{https://openai.com/index/introducing-gpt-5-2/}},
  year         = {2025}
}

@ARTICLE{proactiveVA_vis26,
  author={Zhao, Yuheng and Shu, Xueli and Fan, Liwen and Gao, Lin and Zhang, Yu and Chen, Siming},
  journal={IEEE Transactions on Visualization and Computer Graphics}, 
  title={{ProactiveVA: Proactive Visual Analytics with LLM-Based UI Agent}}, 
  year={2026},
  volume={32},
  number={1},
  pages={451-461},
  doi={10.1109/TVCG.2025.3642628}}

@ARTICLE{HINTs_vis26,
  author={Lee, Sam Yu-Te and Ma, Kwan-Liu},
  journal={IEEE Transactions on Visualization and Computer Graphics}, 
  title={{HINTs: Sensemaking on Large Collections of Documents With Hypergraph Visualization and INTelligent Agents}}, 
  year={2025},
  volume={31},
  number={9},
  pages={5532-5546},
  doi={10.1109/TVCG.2024.3459961}}

@ARTICLE{lightVA_vis25,
  author={Zhao, Yuheng and Wang, Junjie and Xiang, Linbing and Zhang, Xiaowen and Guo, Zifei and Turkay, Cagatay and Zhang, Yu and Chen, Siming},
  journal={IEEE Transactions on Visualization and Computer Graphics}, 
  title={{LightVA: Lightweight Visual Analytics With LLM Agent-Based Task Planning and Execution}}, 
  year={2025},
  volume={31},
  number={9},
  pages={6162-6177},
  doi={10.1109/TVCG.2024.3496112}}

@inproceedings{hu2024mplug,
    title = "{m{PLUG}-{D}oc{O}wl 1.5: Unified Structure Learning for {OCR}-free Document Understanding}",
    author = "Hu, Anwen  and
      Xu, Haiyang  and
      Ye, Jiabo  and
      Yan, Ming  and
      Zhang, Liang  and
      Zhang, Bo  and
      Zhang, Ji  and
      Jin, Qin  and
      Huang, Fei  and
      Zhou, Jingren",
    editor = "Al-Onaizan, Yaser  and
      Bansal, Mohit  and
      Chen, Yun-Nung",
    year = "2024",
    address = "Miami, Florida, USA",
    publisher = "Association for Computational Linguistics",
    doi = "10.18653/v1/2024.findings-emnlp.175",
    pages = "3096--3120"
}

@ARTICLE{biswas2025vizgenie,
  author={Biswas, Ayan and Turton, Terece L. and Ranasinghe, Nishath Rajiv and Jones, Shawn and Love, Bradley and Jones, William and Hagberg, Aric and Shen, Han-Wei and DeBardeleben, Nathan and Lawrence, Earl},
  journal={IEEE Transactions on Visualization and Computer Graphics}, 
  title={{VizGenie: Toward Self-Refining, Domain-Aware Workflows for Next-Generation Scientific Visualization}}, 
  year={2026},
  volume={32},
  number={1},
  pages={1021-1031},
  doi={10.1109/TVCG.2025.3634655}}

@article{lewis2020retrieval,
  title={{Retrieval-augmented Generation for Knowledge-Intensive NLP Tasks}},
  author={Lewis, Patrick and Perez, Ethan and Piktus, Aleksandra and Petroni, Fabio and Karpukhin, Vladimir and Goyal, Naman and K{\"u}ttler, Heinrich and Lewis, Mike and Yih, Wen-tau and Rockt{\"a}schel, Tim and others},
  journal={Advances in Neural Information Processing Systems},
  volume={33},
  pages={9459--9474},
  year={2020},
  doi={10.48550/arXiv.2005.11401}
}

@INPROCEEDINGS{procko:2024,
  author={Procko, Tyler Thomas and Ochoa, Omar},
  booktitle={Conference on AI, Science, Engineering, and Technology (AIxSET)}, 
  title={{Graph Retrieval-Augmented Generation for Large Language Models: A Survey}}, 
  year={2024},
  pages={166-169},
  doi={10.1109/AIxSET62544.2024.00030}}

@misc{calfire2024perimeters,
  author = {{California Department of Forestry and Fire Protection (CAL FIRE)}},
  year = {2024}, 
  publisher = {California Open Data},
  howpublished = {\url{https://data.ca.gov/dataset/california-fire-perimeters-all}},
}

@incollection{sus_scale,
  author    = {Brooke, John},
  title     = {{SUS: A Quick and Dirty Usability Scale}},
  booktitle = {Usability Evaluation in Industry},
  editor    = {P. W. Jordan and B. Thomas and I. L. McClelland and B. Weerdmeester},
  publisher = {Taylor \& Francis},
  address   = {London, UK},
  year      = {1996},
  pages     = {189--194},
  doi       = {10.1201/9781498710411-35}
}

@misc{bls2026unemployment,
  author = {{U.S. Bureau of Labor Statistics}},
  title = {{Local Area Unemployment Statistics (2010--2020)}},
  year = {2026},
  howpublished = {\url{https://www.bls.gov/lau/}},
}

@inproceedings{analyza,
author = {Dhamdhere, Kedar and McCurley, Kevin S. and Nahmias, Ralfi and Sundararajan, Mukund and Yan, Qiqi},
title = {{Analyza: Exploring Data with Conversation}},
year = {2017},
publisher = {Association for Computing Machinery},
doi = {10.1145/3025171.3025227},
booktitle = {International Conference on Intelligent User Interfaces},
pages = {493–504},
numpages = {12},
location = {Limassol, Cyprus},
series = {IUI '17}
}

@misc{tableauAgent2025,
  title        = {{Tableau Agent}},
 author={Tableau Software},
  howpublished = {\url{https://www.tableau.com/products/tableau-agent}},
  year         = {2026},
  organization = {Tableau (Salesforce, Inc.)}
}

@misc{googleLookerConversationalAnalytics2024,
  author       = {Vijay Venugopal and Greg Michnikov},
  title        = {{Chat with your Business Data – Conversational Analytics Comes to Gemini in Looker}},
  howpublished = {\url{https://cloud.google.com/blog/products/business-intelligence/conversational-analytics-in-looker-is-now-in-preview}},
  year         = {2024},
  organization = {Google Cloud}
}

@misc{microsoftPowerBIQA2025,
  author       = {{Microsoft}},
  title        = {{Q\&A for Power BI Business Users}},
  howpublished = {\url{https://learn.microsoft.com/en-us/power-bi/consumer/end-user-q-and-a}},
  year         = {2025},
  note         = {Accessed: 2026-03-31}
}

@ARTICLE{maddigan2023chat2vis,
  author={Maddigan, Paula and Susnjak, Teo},
  journal={IEEE Access}, 
  title={{Chat2VIS: Generating Data Visualizations via Natural Language using ChatGPT, Codex and GPT-3 Large Language Models}}, 
  year={2023},
  volume={11},
  number={},
  pages={45181-45193},
  doi={10.1109/ACCESS.2023.3274199}}

@inproceedings{dibia2023lida,
    title = "{{LIDA}: A Tool for Automatic Generation of Grammar-Agnostic Visualizations and Infographics using Large Language Models}",
    author = "Dibia, Victor",
    editor = "Bollegala, Danushka  and
      Huang, Ruihong  and
      Ritter, Alan",
    year = "2023",
    publisher = "Association for Computational Linguistics",
    doi = "10.18653/v1/2023.acl-demo.11",
    pages = "113--126"
}

@article{Bai2022ConstitutionalAH,
  title     = {{Constitutional AI: Harmlessness from AI Feedback}},
  author    = {Bai, Yuntao and Kadavath, Saurav and Kundu, Sandipan and Askell, Amanda and Kernion, John and Jones, Andy and Chen, Anna and Goldie, Anna and Mirhoseini, Azalia and McKinnon, Cameron and others},
  journal   = {arXiv preprint arXiv:2212.08073},
  year      = {2022},
  doi       = {10.48550/arXiv.2212.08073},
  url       = {https://doi.org/10.48550/arXiv.2212.08073}
}

@inproceedings{pirolli2005sensemaking,
  author    = {Pirolli, Peter and Card, Stuart},
  title     = {{The Sensemaking Process and Leverage Points for Analyst Technology as Identified through Cognitive Task Analysis}},
  booktitle = {Proceedings of the International Conference on Intelligence Analysis},
  year      = {2005},
  pages     = {2--4},
  note      = {\url{https://www.semanticscholar.org/paper/The-Sensemaking-Process-and-Leverage-Points-for-as-Pirolli-Card/f6b54379043d0ee28bea45555f481af1a693c16c}}
}

@ARTICLE{segel:2010,
  author={Segel, Edward and Heer, Jeffrey},
  journal={IEEE Transactions on Visualization and Computer Graphics}, 
  title={Narrative Visualization: Telling Stories with Data}, 
  year={2010},
  volume={16},
  number={6},
  pages={1139-1148},
  doi={10.1109/TVCG.2010.179}}

@article{hullman:2013,
author = {Hullman, Jessica and Drucker, Steven and Henry Riche, Nathalie and Lee, Bongshin and Fisher, Danyel and Adar, Eytan},
title = {{A Deeper Understanding of Sequence in Narrative Visualization}},
year = {2013},
issue_date = {December 2013},
publisher = {IEEE Educational Activities Department},
address = {USA},
volume = {19},
number = {12},
issn = {1077-2626},
url = {https://doi.org/10.1109/TVCG.2013.119},
doi = {10.1109/TVCG.2013.119},
journal = {IEEE Transactions on Visualization and Computer Graphics},
pages = {2406–2415},
numpages = {10}
}

@inproceedings{contextifier,
author = {Hullman, Jessica and Diakopoulos, Nicholas and Adar, Eytan},
title = {{Contextifier: Automatic Generation of Annotated Stock Visualizations}},
year = {2013},
publisher = {Association for Computing Machinery},
doi = {10.1145/2470654.2481374},
booktitle = {Proceedings of the SIGCHI Conference on Human Factors in Computing Systems},
pages = {2707–2716},
numpages = {10},
location = {Paris, France},
series = {CHI '13}
}

@inproceedings{newsviews,
author = {Gao, Tong and Hullman, Jessica and Adar, Eytan and Hecht, Brent and Diakopoulos, Nicholas},
year = {2014},
title = {{NewsViews: An Automated Pipeline for Creating Custom Geovisualizations for News}},
journal = {Conference on Human Factors in Computing Systems - Proceedings},
doi = {10.1145/2556288.2557228}
}

@article{srinivasan2018orko,
title={{Orko: Facilitating Multimodal Interaction for Visual Exploration and Analysis of Networks}},
author={Srinivasan, Arjun and Stasko, John},
journal={IEEE Transactions on Visualization and Computer Graphics},
volume={24},
number={1},
pages={511--521},
year={2018},
publisher={IEEE},
doi={10.1109/TVCG.2017.2745219}
}

@article{chowdhury2021miva,
  author={Chowdhury, Imran and Moeid, Abdul and Hoque, Enamul and Kabir, Muhammad Ashad and Hossain, Md. Sabir and Islam, Mohammad Mainul},
  title={{Designing and Evaluating Multimodal Interactions for Facilitating Visual Analysis With Dashboards}},
  journal={IEEE Access},
  volume={9},
  pages={60--71},
  year={2021},
  doi={10.1109/ACCESS.2020.3046623}
}

@inproceedings{setlur2019inferencing,
author = {Setlur, Vidya and Tory, Melanie and Djalali, Alex},
title = {{Inferencing Underspecified Natural Language Utterances in Visual Analysis}},
year = {2019},
isbn = {9781450362726},
publisher = {Association for Computing Machinery},
address = {New York, NY, USA},
url = {https://doi.org/10.1145/3301275.3302270},
doi = {10.1145/3301275.3302270},
booktitle = {International Conference on Intelligent User Interfaces},
pages = {40--51},
numpages = {12},
series = {IUI '19}
}

@article{Wang2025JupybaraOA,
  title={{Jupybara: Operationalizing a Design Space for Actionable Data Analysis and Storytelling with LLMs}},
  author={Huichen Will Wang and Larry Birnbaum and Vidya Setlur},
  journal={CHI Conference on Human Factors in Computing Systems},
  year={2025},
  volume={abs/2501.16661},
  doi = {10.48550/arXiv.2501.16661}
}

@misc{microsoftCopilotExcel,
  author       = {{Microsoft}},
  title        = {{Get Started with Copilot in Excel}},
  howpublished = {\url{https://support.microsoft.com/en-us/office/get-started-with-copilot-in-excel-d7110502-0334-4b4f-a175-a73abdfc118a}},
    year = {2026}
}

@misc{TableauAgent,
  title = {{Tableau Agent}},
  author = {{Tableau}},
  year = {2026},
  howpublished = {\url{https://www.tableau.com/products/tableau-agent}},
}

@article{Hong2023ConversationalAT,
  title={{Conversational AI Threads for Visualizing Multidimensional Datasets}},
  author={Matt-Heun Hong and Anamaria Crisan},
  journal={ArXiv},
  year={2023},
  volume={abs/2311.05590},
  doi={https://doi.org/10.48550/arXiv.2311.05590}
}

@article{Xie2024WaitGPTMA,
  title={{WaitGPT: Monitoring and Steering Conversational LLM Agent in Data Analysis with On-the-Fly Code Visualization}},
  author={Liwenhan Xie and Chengbo Zheng and Haijun Xia and Huamin Qu and Zhu-Tian Chen},
  journal={ArXiv},
  year={2024},
  volume={abs/2408.01703},
 doi = {10.1145/3654777.3676374},
}

@inproceedings{jurado2026iconva,
  author={Jurado Gonz{\'a}lez, Rub{\'e}n and Puig, Anna and Rodr{\'i}guez, Inmaculada},
  title={{IConVA: Interaction-Aware Conversational Visual Analytics}},
  booktitle={EuroVis 2026 - Posters and Demos},
  publisher={The Eurographics Association},
  year={2026},
  doi={10.2312/evpd.20261011}
}

@article{hoque2017applying,
  title={{Applying Pragmatics Principles for Interaction with Visual Analytics}},
  author={Hoque, Enamul and Setlur, Vidya and Tory, Melanie and Dykeman, Isaac},
  journal={IEEE Transactions on Visualization and Computer Graphics},
  volume={24},
  number={1},
  pages={309--318},
  year={2017},
  publisher={IEEE},
 doi = {10.1109/TVCG.2017.2744684}
}

@article{ARSLAN20243781,
title = {{A Survey on RAG with LLMs}},
journal = {Procedia Computer Science},
volume = {246},
pages = {3781-3790},
year = {2024},
note = {International Conference on Knowledge Based and Intelligent information and Engineering Systems},
doi = {https://doi.org/10.1016/j.procs.2024.09.178},
author = {Muhammad Arslan and Hussam Ghanem and Saba Munawar and Christophe Cruz}
}

@inproceedings{fan:survey:2024,
author = {Fan, Wenqi and Ding, Yujuan and Ning, Liangbo and Wang, Shijie and Li, Hengyun and Yin, Dawei and Chua, Tat-Seng and Li, Qing},
title = {{A Survey on RAG Meeting LLMs: Towards Retrieval-Augmented Large Language Models}},
year = {2024},
isbn = {9798400704901},
publisher = {Association for Computing Machinery},
address = {New York, NY, USA},
url = {https://doi.org/10.1145/3637528.3671470},
doi = {10.1145/3637528.3671470},
booktitle = {Proceedings of the 30th ACM SIGKDD Conference on Knowledge Discovery and Data Mining},
pages = {6491–6501},
numpages = {11},
location = {Barcelona, Spain},
series = {KDD '24}
}

@misc{gao2024retrievalaugmentedgenerationlargelanguage,
  title={{Retrieval-Augmented Generation for Large Language Models: A Survey}},
  author={Yunfan Gao and Yun Xiong and Xinyu Gao and Kangxiang Jia and Jinliu Pan and Yuxi Bi and Yi Dai and Jiawei Sun and Meng Wang and Haofen Wang},
  year={2024},
  eprint={2312.10997},
  archivePrefix={arXiv},
  primaryClass={cs.CL},
  url={https://arxiv.org/abs/2312.10997},
  doi={10.48550/arXiv.2312.10997}
}

@ARTICLE{voyager,
  author={Wongsuphasawat, Kanit and Moritz, Dominik and Anand, Anushka and Mackinlay, Jock and Howe, Bill and Heer, Jeffrey},
  journal={IEEE Transactions on Visualization and Computer Graphics}, 
  title={{Voyager: Exploratory Analysis via Faceted Browsing of Visualization Recommendations}}, 
  year={2016},
  volume={22},
  number={1},
  pages={649-658},
  doi={10.1109/TVCG.2015.2467191}}

@article{kim:2021,
author = {Kim, Dae Hyun and Setlur, Vidya and Agrawala, Maneesh},
title = {{Towards Understanding How Readers Integrate Charts and Captions: A Case Study with Line Charts}},
year = {2021},
isbn = {9781450380966},
publisher = {Association for Computing Machinery},
address = {New York, NY, USA},
url = {https://doi.org/10.1145/3411764.3445443},
doi = {10.1145/3411764.3445443},
booktitle = {Proceedings of the 2021 CHI Conference on Human Factors in Computing Systems},
articleno = {610},
numpages = {11},
location = {Yokohama, Japan},
series = {CHI '21}
}

@ARTICLE{schneiderman:1983,
  author={Shneiderman, Ben},
  journal={Computer}, 
  title={{Direct Manipulation: A Step Beyond Programming Languages}}, 
  year={1983},
  volume={16},
  number={8},
  pages={57-69},
  doi={10.1109/MC.1983.1654471}}

@article{heer:2012,
author = {Heer, Jeffrey and Shneiderman, Ben},
title = {{Interactive Dynamics for Visual Analysis}},
year = {2012},
issue_date = {April 2012},
publisher = {Association for Computing Machinery},
address = {New York, NY, USA},
volume = {55},
number = {4},
issn = {0001-0782},
url = {https://doi.org/10.1145/2133806.2133821},
doi = {10.1145/2133806.2133821},
journal = {Commun. ACM},
pages = {45–54},
numpages = {10}
}

@inproceedings{horwitz:1999,
author = {Horvitz, Eric},
title = {{Principles of Mixed-Initiative User Interfaces}},
year = {1999},
isbn = {0201485591},
publisher = {Association for Computing Machinery},
doi = {10.1145/302979.303030},
booktitle = {Proceedings of the SIGCHI Conference on Human Factors in Computing Systems},
pages = {159–166},
numpages = {8},
location = {Pittsburgh, Pennsylvania, USA},
series = {CHI '99}
}

@inproceedings{marshall:1998,
author = {Marshall, Catherine C.},
title = {{Toward an Ecology of Hypertext Annotation}},
year = {1998},
publisher = {Association for Computing Machinery},
doi = {10.1145/276627.276632},
booktitle = {ACM Conference on Hypertext and Hypermedia: Links, Objects, Time and Space},
pages = {40–49},
numpages = {10},
series = {HYPERTEXT '98}
}

@inproceedings{psallidas:2018,
author = {Psallidas, Fotis and Wu, Eugene},
title = {{Provenance for Interactive Visualizations}},
year = {2018},
publisher = {Association for Computing Machinery},
doi = {10.1145/3209900.3209904},
booktitle = {Workshop on Human-In-the-Loop Data Analytics},
numpages = {8},
series = {HILDA}
}

@INPROCEEDINGS {datatales,
author = { Sultanum, Nicole and Srinivasan, Arjun },
booktitle = { 2023 IEEE Visualization and Visual Analytics (VIS) },
title = {{ DATATALES: Investigating the use of Large Language Models for Authoring Data-Driven Articles }},
year = {2023},
volume = {},
ISSN = {},
pages = {231-235},
doi = {10.1109/VIS54172.2023.00055},
url = {https://doi.ieeecomputersociety.org/10.1109/VIS54172.2023.00055},
publisher = {IEEE Computer Society}}

@inproceedings{amershi:2019,
author = {Amershi, Saleema and Weld, Dan and Vorvoreanu, Mihaela and Fourney, Adam and Nushi, Besmira and Collisson, Penny and Suh, Jina and Iqbal, Shamsi and Bennett, Paul N. and Inkpen, Kori and Teevan, Jaime and Kikin-Gil, Ruth and Horvitz, Eric},
title = {{Guidelines for Human-AI Interaction}},
year = {2019},
isbn = {9781450359702},
publisher = {Association for Computing Machinery},
address = {New York, NY, USA},
url = {https://doi.org/10.1145/3290605.3300233},
doi = {10.1145/3290605.3300233},
booktitle = {CHI Conference on Human Factors in Computing Systems},
pages = {1–13},
numpages = {13},
series = {CHI '19}
}

@Article{saleh:2024,
journal={Humanities and Social Sciences Communications},
author={Saleh Afroogh and Ali Akbari and Emmie Malone and Mohammadali Kargar and Hananeh Alambeigi},
title={{Trust in AI: Progress, Challenges, and Future Directions}},
year={2024},
pages={1-30},
volume={11},
number={1},
doi={10.1057/s41599-024-04044-8},
url={https://ideas.repec.org/a/pal/palcom/v11y2024i1d10.1057_s41599-024-04044-8.html},
}

@inproceedings{mehta-varma-2023-llm,
    title = "{{LLM}-{RM} at {S}em{E}val-2023 Task 2: Multilingual Complex {NER} Using {XLM}-{R}o{BERT}a}",
    author = "Mehta, Rahul  and
      Varma, Vasudeva",
    booktitle = "International Workshop on Semantic Evaluation",
    year = "2023",
    publisher = "Association for Computational Linguistics",
    doi = "10.18653/v1/2023.semeval-1.62",
    pages = "453--456"
}

@article{liu-etal-2024-lost,
    title = "{Lost in the Middle: How Language Models Use Long Contexts}",
    author = "Liu, Nelson F.  and
      Lin, Kevin  and
      Hewitt, John  and
      Paranjape, Ashwin  and
      Bevilacqua, Michele  and
      Petroni, Fabio  and
      Liang, Percy",
    journal = "Transactions of the Association for Computational Linguistics",
    volume = "12",
    year = "2024",
    publisher = "MIT Press",
    doi = "10.1162/tacl_a_00638",
    pages = "157--173"
}

@ARTICLE{showme,
  author={Mackinlay, Jock and Hanrahan, Pat and Stolte, Chris},
  journal={IEEE Transactions on Visualization and Computer Graphics}, 
  title={{Show Me: Automatic Presentation for Visual Analysis}}, 
  year={2007},
  volume={13},
  number={6},
  pages={1137-1144},
  doi={10.1109/TVCG.2007.70594}}

@inproceedings{santhanam-etal-2022-colbertv2,
    title = "{{C}ol{BERT}v2: Effective and Efficient Retrieval via Lightweight Late Interaction}",
    author = "Santhanam, Keshav  and
      Khattab, Omar  and
      Saad-Falcon, Jon  and
      Potts, Christopher  and
      Zaharia, Matei",
    editor = "Carpuat, Marine  and
      de Marneffe, Marie-Catherine  and
      Meza Ruiz, Ivan Vladimir",
    month = jul,
    year = "2022",
    address = "Seattle, United States",
    publisher = "Association for Computational Linguistics",
    url = "https://aclanthology.org/2022.naacl-main.272/",
    doi = "10.18653/v1/2022.naacl-main.272",
    pages = "3715--3734"
}

@article{Cui2018DataSitePV,
  title={DataSite: Proactive visual data exploration with computation of insight-based recommendations},
  author={Cui, Zhao and Badam, S Karthik and Yal{\c{c}}in, Mehmet {\"A}dnan and Elmqvist, Niklas},
  journal={Information Visualization},
  volume={18},
  number={2},
  pages={251--267},
  year={2019},
  publisher={SAGE Publications Sage UK: London, England},
  doi={10.1177/1473871618806555}
}

@inproceedings{hearst2019toward,
  title={{Toward Interface Defaults for Vague Modifiers in Natural Language Interfaces for Visual Analysis}},
  author={Hearst, Marti and Tory, Melanie and Setlur, Vidya},
  booktitle={2019 IEEE Visualization Conference (VIS)},
  pages={21--25},
  year={2019},
  organization={IEEE},
  doi={10.1109/VISUAL.2019.8933569}
}

@incollection{Keim2008,
  title={Visual analytics: Definition, process, and challenges},
  author={Keim, Daniel A and Andrienko, Gennady and Fekete, Jean-Daniel and G{\"o}rg, Carsten and Kohlhammer, J{\"o}rn and Melan{\c{c}}on, Guy},
  booktitle={Information visualization},
  pages={154--175},
  year={2008},
  publisher={Springer},
  doi={10.1007/978-3-540-70956-5_7}
}

@inproceedings{roberts:2007,
  title={State of the Art: Coordinated \& Multiple Views in Exploratory Visualization},
  author={Roberts, Jonathan C},
  booktitle={Fifth International Conference on Coordinated and Multiple Views in Exploratory Visualization (CMV 2007)},
  pages={61--71},
  year={2007},
  organization={IEEE},
  doi={10.1109/CMV.2007.20}
}

@article{Demiralp2017ForesightRD,
  title={Foresight: Rapid data exploration through guideposts},
  author={Demiralp, {\c{C}}a{\u{g}}atay and Haas, Peter J and Parthasarathy, Srinivasan and Pedapati, Tejaswini},
  journal={arXiv preprint arXiv:1709.10513},
  year={2017},
  doi={10.48550/arXiv.1709.10513}
}

@inproceedings{brown:2020,
  author    = {Brown, Tom B. and Mann, Benjamin and Ryder, Nick and Subbiah, Melanie and others},
  title     = {{Language Models are Few-Shot Learners}},
  booktitle = {Proceedings of the 34th International Conference on Neural Information Processing Systems (NeurIPS)},
  year      = {2020},
  pages     = {1877--1901},
  note      = {\url{https://dl.acm.org/doi/abs/10.5555/3495724.3495883}}
}

@article{luan2021sparse,
  title={{Sparse, Dense, and Attentional Representations for Text Retrieval}},
  author={Luan, Yi and Eisenstein, Jacob and Toutanova, Kristina and Collins, Michael},
  journal={Transactions of the Association for Computational Linguistics},
  volume={9},
  pages={329--345},
  year={2021},
  doi={10.1162/tacl_a_00369}
}

@inproceedings{reimers2019sentence,
  title={Sentence-BERT: Sentence Embeddings using Siamese BERT-Networks},
  author={Reimers, Nils and Gurevych, Iryna},
  booktitle={Proceedings of the 2019 Conference on Empirical Methods in Natural Language Processing and the 9th International Joint Conference on Natural Language Processing (EMNLP-IJCNLP)},
  pages={3982--3992},
  year={2019},
  doi={10.18653/v1/D19-1410}
}

@article{latif-kori:2022,
author = {Latif, Shahid and Zhou, Zheng and Kim, Yoon and Beck, Fabian and Kim, Nam Wook},
title = {{Kori: Interactive Synthesis of Text and Charts in Data Documents}},
year = {2022},
issue_date = {Jan. 2022},
publisher = {IEEE Educational Activities Department},
address = {USA},
volume = {28},
number = {1},
issn = {1077-2626},
url = {https://doi.org/10.1109/TVCG.2021.3114802},
doi = {10.1109/TVCG.2021.3114802},
journal = {IEEE Transactions on Visualization and Computer Graphics},
month = jan,
pages = {184–194},
numpages = {11}
}

@inproceedings{zhou:2021,
author = {Zhou, Zhilan and Wen, Ximing and Wang, Yue and Gotz, David},
title = {{Modeling and Leveraging Analytic Focus During Exploratory Visual Analysis}},
year = {2021},
isbn = {9781450380966},
publisher = {Association for Computing Machinery},
address = {New York, NY, USA},
url = {https://doi.org/10.1145/3411764.3445674},
doi = {10.1145/3411764.3445674},
booktitle = {Proceedings of the 2021 CHI Conference on Human Factors in Computing Systems},
articleno = {21},
numpages = {15},
location = {Yokohama, Japan},
series = {CHI '21}
}

@article{zhou2023designspace,
  author={Zhou, Zhilan and Wang, Wenyuan and Guo, Mengtian and Wang, Yue and Gotz, David},
  title={{A Design Space for Surfacing Content Recommendations in Visual Analytic Platforms}},
  journal={IEEE Transactions on Visualization and Computer Graphics},
  volume={29},
  number={1},
  pages={84--94},
  year={2023},
  doi={10.1109/TVCG.2022.3209445}
}

@inproceedings{datadive,
author = {Kim, Hyunwoo and Le, Khanh Duy and Lim, Gionnieve and Kim, Dae Hyun and Hong, Yoo Jin and Kim, Juho},
title = {{DataDive: Supporting Readers' Contextualization of Statistical Statements with Data Exploration}},
year = {2024},
isbn = {9798400705083},
publisher = {Association for Computing Machinery},
address = {New York, NY, USA},
url = {https://doi.org/10.1145/3640543.3645155},
doi = {10.1145/3640543.3645155},
booktitle = {Proceedings of the 29th International Conference on Intelligent User Interfaces},
pages = {623–639},
numpages = {17},
location = {Greenville, SC, USA},
series = {IUI '24}
}

@misc{almanac,
      title={{Almanac: An API for Recommending Text Annotations For Time-Series Charts Using News Headlines}}, 
      author={Terrell Ibanez and Vidya Setlur and Maneesh Agrawala},
      year={2023},
      eprint={2312.03278},
      archivePrefix={arXiv},
      primaryClass={cs.HC},
      url={https://arxiv.org/abs/2312.03278}, 
}

@inproceedings{thomas_assessing_trust,
author = {Thomas, Ian and Oh, Song Young and Szafir, Danielle Albers},
title = {Assessing User Trust in Active Learning Systems: Insights from Query Policy and Uncertainty Visualization},
year = {2024},
isbn = {9798400705083},
publisher = {Association for Computing Machinery},
address = {New York, NY, USA},
url = {https://doi.org/10.1145/3640543.3645207},
doi = {10.1145/3640543.3645207},
booktitle = {Proceedings of the 29th International Conference on Intelligent User Interfaces},
pages = {772–786},
numpages = {15},
location = {Greenville, SC, USA},
series = {IUI '24}
}
